# Title:

# An AI Emulator of State-of-the-Art Climate Models with Increased Agilities

## Authors:

Kai Man[1,2], Shilong Piao[2]*, Baoxiang Pan[1]*, Wenju Cai[3,4,5,6]*, Graham Simpkins[7], Yoo-Geun Ham[8], Niklas Boers[9,10], Xiaodong Zeng[1], Guangliang Liu[11,12], Bo Lu[13,14], Ziniu Xiao[1], Tengjiao Wang[15,16], Jian Lu[17], Yujie Miao[1], Wenwen Yang[1], Yurong Hou[18], Anyi Liu[1], Wenzhu Wang[1], Yonghao Wang[1], Menghan Li[1], Duan Zhang[1], Weihan Ma[1], Weiqi Wang[1], Yijie Jin[1] and Xichen Li[19,20,1]*

## Abstract

Climate projections from Earth system models remain computationally expensive, limiting exploration of emission scenarios and mechanistic understanding[1–3]. Here we develop an AI-based climate emulator that replicates core capabilities of Coupled Model Intercomparison Project 6 (CMIP6) models through a predict–constrain framework. A supervised predictor[4–15] advances the coupled climate state forward in time, while a diffusion-based[16–18] constrainer trained on climatological priors refines outputs toward climatically coherent configurations conditioned on greenhouse gas forcings and the formulation of each CMIP6 model. Trained on 10 CMIP6 models, the emulator maintains stable multi-century integrations, reproduces model-specific climatologies and inter-model structural differences, and exhibits reasonable climate sensitivity[19,20]. It projects twenty-first-century changes across multiple emission scenarios, capturing spatial patterns of warming, precipitation redistribution, sea ice loss, and large-scale circulation changes. At dramatically reduced computational cost, the framework enables rapid ensemble generation for uncertainty quantification and mechanistic experimentation, as demonstrated through a case study disentangling thermodynamic constraints from tropical Pacific SST-gradient effects on projected Walker Circulation weakening[21–24]. By unifying the behaviors of multiple CMIP6 models within a single emulator while preserving climatic coherence, this framework has transformative potential to complement Earth system models, expanding capabilities for climate attribution, scenario exploration, and future climate assessments.

# Introduction

Artificial intelligence (AI) has achieved transformative success in weather forecasting and in improving climate model components[4–8]. Neural networks now improve parameterizations of subgrid-scale processes—atmospheric convection, cloud microphysics, and turbulence—by learning from high-resolution simulations while maintaining computational efficiency[25–27]. More ambitiously, models such as FourCastNet[4], Pangu-Weather[5], GraphCast[6], FengWu[7], and FuXi[8] have learned to advance the entire atmospheric state directly from reanalysis, producing skillful medium-range forecasts orders of magnitude faster than numerical weather prediction. Despite architectural differences, these systems share a fundamental approach: learning an autoregressive mapping in which predictive skill derives almost entirely from the preceding state[5,6]. These capabilities have since been extended to probabilistic forecasting via diffusion models[13,28], environmental forecasting with aerosol-weather interactions[14], and subseasonal-to-seasonal predictions incorporating ocean and land states[9,29], yet a fully coupled climate emulator—spanning atmosphere, deep ocean, and cryosphere, aware of its uncertainty and responsive to evolving forcings—remains unrealized[30,31].

Extending machine learning from weather to climate timescales requires fundamentally different approaches, and despite progress, a comprehensive framework for climate projection remains elusive. Models such as ClimaX[9], Aurora[10], ACE[11], and NeuralGCM[12] demonstrate emerging capabilities in generating long-term simulations and incorporating model physics, yet a critical gap persists: weather forecasting succeeds because atmospheric evolution at daily-to-weekly timescales is dominated by autoregressive dynamics[32], while external forcings increasingly govern climate trajectories over longer timescales[33–35]. Small data-driven errors introduced at each time step—inevitable in autoregressive models learned from data rather than physical laws—remain inconsequential over days but accumulate over years to decades, driving simulated climate toward spurious states. At climate timescales spanning decades to centuries, the accumulated influences of evolving anthropogenic and natural forcings become paramount[19,20,36,37], yet these external forcing are difficult to faithfully encode in autoregressive frameworks trained on historical data alone. No existing approach fully captures the relationship between climate trajectories, model physics, and forcing-response relationships that characterizes projections in multi-model ensembles such as the Coupled Model Intercomparison Project (CMIP)[1–3].

The prospect of emulating CMIP models through artificial intelligence will substantially expand the capacity for climate projection, uncertainty quantification, and mechanistic understanding[38,39]. Advances in generative modeling—particularly autoregressive transformers[40] and probabilistic diffusion models[16–18] powering state-of-the-art multi-modal generation[33]—suggest promising pathways toward this goal. Realizing this potential demands that the emulator inherit the scope and capability of the physical Earth system models it seeks to emulate[1,42,43]: a fully coupled system spanning atmosphere, ocean, and sea ice; stable integration over centennial timescales; reproduction of internal variability inherent to the climate system[36,37,44]; forcing responses and climate sensitivity comparable to physical models[19,20]; and critically, the ability to capture structural differences among diverse CMIP models that encode distinct representations of the same underlying physics[2,3]. Meeting these criteria would substantially augment the capabilities of present physics-based Earth system models, enabling rapid exploration of forcing scenarios and mechanistic perturbations that remain computationally prohibitive with traditional models[33,45], while deepening understanding of the physical processes governing climate responses and informing future climate assessments.

Here we develop an AI emulator that meets these requirements. The emulator produces coupled state variables spanning the atmosphere, ocean, and cryosphere—including three-dimensional atmospheric and oceanic fields, as well as sea ice concentration and thickness—for 10 CMIP6 models. It faithfully reproduces the three-dimensional structure of climatological mean states, climate variability, and projected changes under $CO_2$ forcing across multiple emission scenarios. As a demonstration of its scientific utility, we analyze the mechanisms underlying projected Walker Circulation weakening[46,47]—a phenomenon whose physical drivers remain a subject of ongoing discussion[21–24].

## AI Earth System Emulator Architecture

We develop a hybrid architecture coupling a forecasting model with a diffusion-based generative climate model (Fig. 1a, b): a spatiotemporal transformer produces a preliminary one-step-ahead forecast that, due to inevitable model errors, departs slightly from the climatically coherent manifold (red curves in Fig. 1a); a pretrained diffusion model then corrects these small errors through iterative denoising, guiding the state back toward the manifold (blue dashed trajectory in Fig. 1a) while preserving temporal continuity. This predict–constrain cycle (Fig. 1b) prevents integration drift and improves physical fidelity across multi-century integration. This architecture also enables emulation of multiple CMIP6 models within a single framework, capturing the distinct behaviors of each while incorporating external forcing, mainly through a conditioning framework based on learned embeddings[48].

We train and evaluate the model on simulation results from 10 CMIP6 models (Extended Data Table 1). The training encompasses comprehensive state variables of atmospheric and oceanic systems, as well as sea ice variables including concentration and thickness. The training set comprises historical runs from 1850–1979, and projections under SSP1-2.6 and SSP5-8.5 scenarios; while test sets include historical simulations from 1980–2014 and projections under SSP2-4.5 and SSP3-7.0 scenarios. This division ensures the model is evaluated on unseen time periods, forcing scenarios, and climate states, testing its generalization beyond the training distribution.

The effect of this predict-constrain refinement cycle is evident in practice. The forecaster alone produces Walker Circulation patterns contaminated by spurious small-scale structures; diffusion constraint removes these artifacts while preserving coherent large-scale overturning (Fig. 1c). Tropical Pacific SST correlations against the Niño 3.4 index develop unrealistic fine-scale patterns that obscure the canonical ENSO fingerprint; diffusion constraint recovers smooth, physically meaningful patterns (Fig. 1d). The power spectra of precipitation from the forecaster deviate from climatological distributions; diffusion refinement constrains them back toward physically consistent structure (Fig. 1e). Collectively, the diffusion component acts as a learned physical constraint, continuously guiding predictions toward the manifold of plausible states for the target model and forcing regime.

Overall, this pretrained AI model can be deployed as a CMIP-class emulator, simultaneously reproducing the distinct behaviors of 10 CMIP6 models at a dramatically reduced computational cost compared to traditional Earth system models.

## AI Emulator Fidelity: Climatology, Stability, and Projection

The AI emulator accurately reproduces the climatological mean states of the 10 CMIP6 models across the atmosphere, ocean, and cryosphere (Fig. 2). Spatial patterns of annual mean surface air temperature, precipitation, and sea surface temperature (SST) from the emulator closely match the CMIP6 multi-model ensemble mean over the test period (1980–2014), capturing both large-scale gradients and regional features (Fig. 2a–c). Sea ice concentration in both Arctic and Antarctic regions is faithfully replicated (Fig. 2d–e). Notably, the emulator also captures large-scale circulation patterns essential for climate dynamics: the zonal mass stream function of the Walker Circulation exhibits the characteristic overturning cells (Fig. 2f), while the Atlantic Meridional Overturning Circulation displays the correct vertical structure and meridional extent, with magnitudes consistent with those of CMIP6 models (Fig. 2g). This agreement demonstrates that the AI model has learned the fundamental spatial structures and relationships governing the climate system across diverse model formulations.

Beyond reproducing ensemble-mean climatology, the emulator faithfully captures the distinct characteristics of individual CMIP6 models. Spatial patterns of surface air temperature, precipitation, sea surface temperature, sea ice concentration, Walker Circulation, and AMOC from each source model—including model-specific biases such as the double-ITCZ problem—are accurately replicated (Extended Data Figs. 1–6), demonstrating that the learned embeddings successfully encode structural differences between climate models. The emulator reproduces the spatial patterns of all key variables with near-perfect fidelity across individual CMIP6 models, achieving spatial correlation coefficients consistently above ~0.97 (typically >0.99, Extended Data Table 2) for each model, and each variable. The emulator also preserves essential temporal dynamics: seasonal cycles of global mean surface temperature and precipitation match both the phase and inter-model spread of CMIP6 models (Extended Data Fig. 7). Importantly, continuous 300-year integrations exhibit long-term stability without climate drift (Extended Data Fig. 8). This stability, achieved without flux corrections or artificial constraints, confirms that the diffusion-based constraint successfully maintains physical consistency over timescales relevant to climate projection.

Quantitative evaluation against the 10 CMIP6 models confirms the emulator's statistical fidelity across variables, vertical levels, and seasons (Fig. 3). The normalized root mean square error (RMSE) between the emulator and individual CMIP6 models (Fig. 3b) is substantially smaller than the intrinsic inter-model spread within the CMIP6 ensemble itself (Fig. 3a), with uniform skill across surface variables and vertical profiles of temperature, humidity, winds, and ocean properties from the surface to 3000-meter depth. Seasonal performance remains robust across all seasons for both atmospheric and oceanic variables. Critically, the emulator preserves model-specific characteristics rather than collapsing toward a multi-model mean (Fig. 3), demonstrating that the learned embeddings successfully capture structural differences between models. These metrics collectively establish that the emulator provides statistically faithful climate representations across diverse model formulations.

The AI emulator generates climatically coherent projections of twenty-first-century climate change across multiple forcing scenarios (Fig. 4). Despite being trained only on SSP1-2.6 and SSP5-8.5 scenarios, the emulator successfully projects climate evolution under SSP2-4.5 and SSP3-7.0, demonstrating robust generalization to unseen forcing trajectories. Projected changes in global mean surface temperature (Fig. 4a), SST (Fig. 4b) and Arctic sea-ice area (Fig. 4c) closely match CMIP6 multi-model means and inter-model spread, capturing both the magnitude of climate responses and the uncertainty across different model formulations, preserving the characteristic spread that reflects structural differences in climate sensitivity and feedback processes. These projections result from complete century-long integrations for each of the 10 emulated CMIP6 models rather than statistical extrapolation, yet require computational resources orders of magnitude smaller than traditional Earth system models — enabling rapid exploration of diverse forcing pathways and large-ensemble experiments for IPCC-class climate assessments.

The emulator reproduces the spatial structure of projected climate changes across forcing scenarios (Extended Data Figs. 9–10). Sea surface temperature projections capture key regional features including amplified North Pacific warming, El Niño-like warming patterns in the tropical Pacific, and asymmetric hemispheric responses with enhanced Northern Hemisphere warming and relative cooling over the Southern Ocean due to deep ocean heat uptake (Extended Data Fig. 9). Sea ice projections show realistic retreat patterns in both polar regions, with the spatial extent and magnitude of ice loss scaling appropriately with forcing scenario (Extended Data Fig. 10). Critically, these spatial patterns emerge consistently across all scenarios—including the unseen SSP2-4.5 and SSP3-7.0 pathways—demonstrating that the emulator has learned the underlying physical relationships governing regional climate responses rather than memorizing scenario-specific patterns. This capability enables detailed regional impact assessments across diverse emission trajectories.

## Projected Weakening of Walker Circulation from Emulator

The projected weakening of the Pacific Walker Circulation under greenhouse warming provides a demanding benchmark for evaluating whether the AI emulator captures physical responses of the coupled climate system (Fig. 5). The Walker Circulation[47], coupled with ocean variability through the Bjerknes feedback, fundamentally controls tropical rainfall patterns and global teleconnections[46]. Climate models project its weakening as atmospheric water vapor increases faster than precipitation under warming, requiring reduced convective mass flux[21,22]. However, this thermodynamic expectation is modulated by changes in the zonal SST gradient, which can partially offset or even reverse the weakening on decadal timescales[50–53]. Indeed, the Interdecadal Pacific Oscillation has produced observed circulation strengthening since 1979, contrary to many model projections[43,54–56]. This interplay between thermodynamic and dynamic controls makes the Walker Circulation a demanding test for the AI emulator.

The emulator successfully reproduces the robust weakening of the Pacific Walker Circulation projected by CMIP6 models under greenhouse warming across different SSP scenarios (Fig. 5a). The weakening scales with radiative forcing, from a modest reduction of ~3.6% under SSP1-2.6 to substantial weakening of ~10.2% under SSP5-8.5, tightly tracking the CMIP6 results. This circulation weakening is associated with projected El Niño-like SST changes characterized by amplified warming in the eastern equatorial Pacific (Fig. 5b)—which reduce the zonal SST gradient by roughly 0.3K to 0.9K across scenarios—and is accompanied by enhanced tropical convection and precipitation over the equatorial Pacific increasing from 2.5% to 6.1% (Fig. 5c). The emulated patterns closely match CMIP6 results, with the overall weakening tendency and its physical coupling to SST gradient and precipitation changes robustly captured across all scenarios.

Beyond reproducing projected circulation changes, the AI emulator captures the fundamental thermodynamic relationships governing the climate system's response to greenhouse warming (Fig. 6a–c). The relationship between global total water vapor and surface temperature change follows the theoretical Clausius-Clapeyron scaling of approximately 7.8% per Kelvin with exceptionally high correlation ($R > 0.99$), demonstrating that the emulator has learned this thermodynamic constraint (Fig. 6a). Similarly, the emulator captures the canonical hydrological sensitivity of approximately 1.5% per Kelvin relating precipitation increase to temperature change (Fig. 6b), reflecting the energetic constraint on global precipitation. The relationship between water vapor and precipitation changes is also well reproduced (Fig. 6c). These tight correlations across multiple SSP scenarios and all 10 emulated CMIP6 models confirm that projected circulation changes emerge from physically grounded representations of coupled atmosphere–ocean thermodynamics.

Analysis of Walker Circulation changes reveals the principal physical drivers of its projected weakening (Fig. 6d–f). Walker Circulation weakening shows statistically significant correlation with global mean temperature changes ($R = -0.69$ in CMIP6 and $-0.53$ in emulator; Fig. 6d), but exhibits stronger correlation ($R > 0.8$ in both CMIP6 and emulator) with the tropical Pacific zonal SST gradient—specifically the difference between western and eastern Pacific warming (Fig. 6e). Thus, projected Walker

Circulation changes are associated with anthropogenic warming, but more tightly coupled to an El Niño-like SST change pattern. The weakening also correlates with the difference between water vapor and precipitation increases (Fig. 6f), consistent with the theoretical framework[22]. Taken together, these emulator results are consistent with the CMIP6 simulations, indicating that Walker Circulation weakening primarily reflects the imbalance between anthropogenic warming-driven water vapor and precipitation increases, modulated by the evolution of the tropical Pacific zonal SST gradient.

# Discussion

We have developed an AI-based climate emulator that replicates the most fundamental capabilities of CMIP-class Earth system models through a predict–constrain framework leveraging complementary strengths: the predictor excels at capturing temporal autocorrelation and producing deterministic forward predictions from preceding states, while the constrainer ensures emulated states remain within the distribution of climatically coherent configurations — a coupling that proves essential for stable multi-centennial integrations. The architecture's ability to condition on both model identity and external forcing enables a single framework to emulate 10 CMIP6 models while preserving their distinct structural characteristics and exhibiting consistent climate sensitivity, bridging the autoregressive prediction paradigm that succeeds in weather forecasting with the forcing-conditioned projection framework required for climate timescales. Together, these capabilities achieve key climate modeling goals: long-term stability without drift, appropriate sensitivity to greenhouse gas forcing, and consistent projections across multiple emission scenarios.

In addition to reproducing stable projections across forcing scenarios, the emulator — by learning from CMIP6 models — captures fundamental thermodynamic constraints, including Clausius-Clapeyron scaling of water vapor and energetic limitations on precipitation, demonstrating learned physical consistency rather than mere statistical fitting. Important limitations remain, however: the current framework incorporates only $CO_2$ forcing, and lacks representation of aerosols, methane, ozone, and comprehensive land surface processes. Future development should address these gaps by incorporating additional forcing agents, improving stochastic parameterizations and ensemble generation techniques, and coupling interactive land and biogeochemical components to achieve comprehensive Earth system representation comparable to state-of-the-art CMIP models. We believe this framework represents an early step toward the vision of IPCC-class AI emulators. With continued advances in model architectures and more comprehensive training sets — including large-ensemble Earth system model simulations[57] — AI emulators could increasingly serve as valuable complements to Earth system model development, accelerating both simulation design and climate projection.

The dramatically reduced computational cost of AI emulation substantially expands the capabilities of traditional Earth system models, enabling exploration of more emission scenarios and initial and boundary condition ensembles that remain otherwise prohibitively expensive. The AI framework also enables targeted perturbation of variables and boundary conditions, facilitating mechanistic investigation with greater flexibility. Because the emulator preserves fundamental climatic relationships — thermodynamic scaling, coupled ocean–atmosphere feedbacks, etc. — it offers a useful complement to Earth system models for climate attribution studies. Furthermore, given that diffusion models are inherently stochastic, the emulator naturally produces probabilistic distributions rather than deterministic trajectories. This allows for more robust quantification of uncertainty in climate projections.

Beyond computational gains, unifying multiple CMIP6 models within a single emulator offers distinct scientific advantages. By encoding diverse model formulations within a shared learned representation, the framework enables systematic decomposition of projection uncertainty into components arising from model structure, forcing pathways, and internal variability — a separation difficult to achieve when models are developed independently across modeling centers. This unified representation facilitates direct inter-model comparison under identical conditions, clarifying how differences in parameterization schemes propagate into divergent projections and enabling more robust constraints on plausible climate futures. It further offers a pathway for multi-model bias correction, potentially producing projections that better reflect observed climate behavior. As AI emulators mature to incorporate comprehensive forcings and processes, they are poised to complement traditional models in future IPCC assessments, enabling more thorough exploration of climate futures than either approach could achieve alone.

# References:

1. Eyring, V. *et al.* Overview of the Coupled Model Intercomparison Project Phase 6 (CMIP6) experimental design and organization. *Geosci. Model Dev.* **9**, 1937–1958 (2016).
2. Knutti, R., Furrer, R., Tebaldi, C., Cermak, J. & Meehl, G. A. Challenges in combining projections from multiple climate models. *J. Climate* (2010) doi:10.1175/2009JCLI3361.1.
3. Tebaldi, C. & Knutti, R. The use of the multi-model ensemble in probabilistic climate projections. *Philos. Trans. R. Soc. A: Math. Phys. Eng. Sci.* **365**, 2053–2075 (2007).
4. Kurth, T. *et al.* FourCastNet: accelerating global high-resolution weather forecasting using adaptive fourier neural operators. *Platform for Advanced Scientific Computing Conf. (PASC)* (2023) doi:10.1145/3592979.3593412.
5. Bi, K. *et al.* Accurate medium-range global weather forecasting with 3D neural networks. *Nature* **619**, 533–538 (2023).
6. Lam, R. *et al.* Learning skillful medium-range global weather forecasting. *Science* **382**, 1416–1421 (2023).
7. Chen, K. *et al.* The operational medium-range deterministic weather forecasting can be extended beyond a 10-day lead time. *Commun. Earth Environ.* **6**, 518 (2025).
8. Sun, X. *et al.* A data-to-forecast machine learning system for global weather. *Nat. Commun.* **16**, 6658 (2025).
9. Nguyen, T., Brandstetter, J., Kapoor, A., Gupta, J. K. & Grover, A. ClimaX: a foundation model for weather and climate. Preprint at https://doi.org/10.48550/arXiv.2301.10343 (2023).
10. Bodnar, C. *et al.* A foundation model for the Earth system. *Nature* **641**, 1180–1187 (2025).

11. Watt-Meyer, O. *et al.* ACE2: accurately learning subseasonal to decadal atmospheric variability and forced responses. *npj Clim. Atmos. Sci.* **8**, 1–15 (2025).

12. Kochkov, D. *et al.* Neural general circulation models for weather and climate. *Nature* 1–7 (2024) doi:10.1038/s41586-024-07744-y.

13. Price, I. *et al.* Probabilistic weather forecasting with machine learning. *Nature* **637**, 84–90 (2025).

14. Gui, K. *et al.* Advancing operational global aerosol forecasting with machine learning. *Nature* 1–8 (2026) doi:10.1038/s41586-026-10234-y.

15. Allen, A. *et al.* End-to-end data-driven weather prediction. *Nature* **641**, 1172–1179 (2025).

16. Sohl-Dickstein, J., Weiss, E., Maheswaranathan, N. & Ganguli, S. Deep unsupervised learning using nonequilibrium thermodynamics. in *Proceedings of the 32nd International Conference on Machine Learning* 2256–2265 (PMLR, 2015).

17. Ho, J., Jain, A. & Abbeel, P. Denoising diffusion probabilistic models. in *Advances in Neural Information Processing Systems* vol. 33 6840–6851 (Curran Associates, Inc., 2020).

18. Song, Y. *et al.* Score-based generative modeling through stochastic differential equations. in (ICLR, 2020).

19. Knutti, R., Rugenstein, M. A. A. & Hegerl, G. C. Beyond equilibrium climate sensitivity. *Nat. Geosci.* **10**, 727–736 (2017).

20. Forster, P. *et al.* The Earth’s Energy Budget, Climate Feedbacks, and Climate Sensitivity. in *Climate Change 2021: The Physical Science Basis. Contribution of Working Group I to the Sixth Assessment Report of the Intergovernmental Panel on Climate Change* (eds Masson-Delmotte, V. et al.) 923–1054 (Cambridge University Press, Cambridge, United

Kingdom and New York, NY, USA, 2021). doi:10.1017/9781009157896.009.

21. Held, I. & Soden, B. Robust responses of the hydrological cycle to global warming. *J. Climate* **19**, 5686–5699 (2006).

22. Vecchi, G. & Soden, B. Global warming and the weakening of the tropical circulation. *J. Climate* **20**, 4316–4340 (2007).

23. McGregor, S. *et al.* Recent Walker circulation strengthening and Pacific cooling amplified by Atlantic warming. *Nat. Clim. Change* **4**, 888–892 (2014).

24. Li, X., Xie, S.-P., Gille, S. T. & Yoo, C. Atlantic-induced pan-tropical climate change over the past three decades. *Nat. Clim. Change* **6**, 275–279 (2016).

25. Yuval, J. & O’Gorman, P. A. Stable machine-learning parameterization of subgrid processes for climate modeling at a range of resolutions. *Nat. Commun.* **11**, 3295 (2020).

26. Brenowitz, N. & Bretherton, C. Prognostic Validation of a Neural Network Unified Physics Parameterization. *Geophys. Res. Lett.* **45**, 6289–6298 (2018).

27. Rasp, S., Pritchard, M. & Gentine, P. Deep learning to represent subgrid processes in climate models. *Proc. Natl Acad. Sci. USA* **115**, 9684–9689 (2018).

28. Yang, S. *et al.* Generative assimilation and prediction for weather and climate. Preprint at https://doi.org/10.48550/arXiv.2503.03038 (2025).

29. Chen, L. *et al.* A machine learning model that outperforms conventional global subseasonal forecast models. *Nat. Commun.* **15**, 6425 (2024).

30. Luo, J.-J. *et al.* AI for atmosphere-ocean sciences: advancements, challenges, and ways forward. *Natl. Sci. Rev.* nwag063 (2026) doi:10.1093/nsr/nwag063.

31. Van Katwyk, P., Fox-Kemper, B., Hewitt, H. T. & Bergen, K. J. Rewiring climate

modeling with machine learning emulators. *Commun. Earth Environ.* **7**, 107 (2026).

32. Kalnay, E. *Atmospheric Modeling, Data Assimilation and Predictability*. (Cambridge University Press, Cambridge, 2012).

33. Bauer, P., Thorpe, A. & Brunet, G. The quiet revolution of numerical weather prediction. *Nature* **525**, 47–55 (2015).

34. Lorenz, E. N. Deterministic nonperiodic flow. *J. Atmos. Sci.* (1963).

35. Hasselmann, K. Stochastic climate models part I. Theory. *Tellus* **28**, 473–485 (1976).

36. Deser, C., Phillips, A., Bourdette, V. & Teng, H. Uncertainty in climate change projections: the role of internal variability. *Climate Dynamics* **38**, 527–546 (2012).

37. Hawkins, E. & Sutton, R. The potential to narrow uncertainty in regional climate predictions. *Bull. Amer. Meteor. Soc.* (2009) doi:10.1175/2009BAMS2607.1.

38. Eyring, V. *et al.* Pushing the frontiers in climate modelling and analysis with machine learning. *Nat. Clim. Change* **14**, 916–928 (2024).

39. Kashinath, K. *et al.* Physics-informed machine learning: case studies for weather and climate modelling. *Philos. Trans. R. Soc. A: Math. Phys. Eng. Sci.* **379**, 20200093 (2021).

40. Vaswani, A. *et al.* Attention is all you need. in *Advances in Neural Information Processing Systems* vol. 30 (Curran Associates, Inc., 2017).

41. Ho, J. *et al.* Video diffusion models. *Adv. Neural Inf. Process. Syst.* **35**, 8633–8646 (2022).

42. Meehl, G. A. *et al.* THE WCRP CMIP3 multimodel dataset: a new era in climate change research. *Bull. Am. Meteorol. Soc.* **88**, 1383–1394 (2007).

43. Kociuba, G. & Power, S. Inability of CMIP5 Models to Simulate Recent Strengthening of the Walker Circulation: Implications for Projections. *J. Climate* **28**, 20–35 (2015).

44. Meehl, G. A. *et al.* Decadal prediction. *Bull. Am. Meteorol. Soc.* (2009) doi:10.1175/2009BAMS2778.1.

45. Schneider, T., Lan, S., Stuart, A. & Teixeira, J. Earth System Modeling 2.0: A Blueprint for Models That Learn From Observations and Targeted High-Resolution Simulations. *Geophys. Res. Lett.* **44**, 12,396-12,417 (2017).

46. Bjerknes, J. Atmospheric teleconnections from the equatorial Pacific. *Mon. Weather Rev.* **97**, 163–172 (1969).

47. Julian, P. R. & Chervin, R. M. A study of the southern oscillation and walker circulation phenomenon. *Mon. Weather Rev.* (1978).

48. Guo, C. & Berkhahn, F. Entity embeddings of categorical variables. Preprint at https://doi.org/10.48550/arXiv.1604.06737 (2016).

49. Peebles, W. & Xie, S. Scalable Diffusion Models with Transformers. Preprint at https://doi.org/10.48550/arXiv.2212.09748 (2023).

50. Heede, U., Fedorov, A. & Burls, N. Time Scales and Mechanisms for the Tropical Pacific Response to Global Warming: A Tug of War between the Ocean Thermostat and Weaker Walker. *J. Climate* **33**, 6101–6118 (2020).

51. Kang, S. M., Watanabe, M. & Gayler, V. Common and Distinct Drivers of Convective Mass Flux and Walker Circulation Changes. *Geophys. Res. Lett.* **52**, e2024GL111897 (2025).

52. Ma, J. & Xie, S. Regional Patterns of Sea Surface Temperature Change: A Source of Uncertainty in Future Projections of Precipitation and Atmospheric Circulation. *J. Climate* **26**, 2482–2501 (2013).

53. Tokinaga, H., Xie, S., Deser, C., Kosaka, Y. & Okumura, Y. Slowdown of the Walker circulation driven by tropical Indo-Pacific warming. *NATURE* **491**, 439–443 (2012).

54. Chung, E.-S. *et al.* Reconciling opposing Walker circulation trends in observations and model projections. *Nat. Clim. Chang.* **9**, 405–412 (2019).

55. Seager, R. *et al.* Strengthening tropical Pacific zonal sea surface temperature gradient consistent with rising greenhouse gases. *Nat. Clim. Chang.* **9**, 517–522 (2019).

56. Wu, M. *et al.* A very likely weakening of Pacific Walker Circulation in constrained near-future projections. *NATURE COMMUNICATIONS* **12**, (2021).

57. Maher, N., Milinski, S. & Ludwig, R. Large ensemble climate model simulations: introduction, overview, and future prospects for utilising multiple types of large ensemble. *Earth Syst. Dyn.* **12**, 401–418 (2021).

58. Perez, E., Strub, F., de Vries, H., Dumoulin, V. & Courville, A. FiLM: visual reasoning with a general conditioning layer. in *AAAI Conference on Artificial Intelligence* (New Orleans, United States, 2018). doi:10.48550/arXiv.1709.07871.

59. Chung, H., Kim, J., Mccann, M. T., Klasky, M. L. & Ye, J. C. Diffusion posterior sampling for general noisy inverse problems. in (2022). doi:10.48550/arXiv.2209.14687.

# Figures

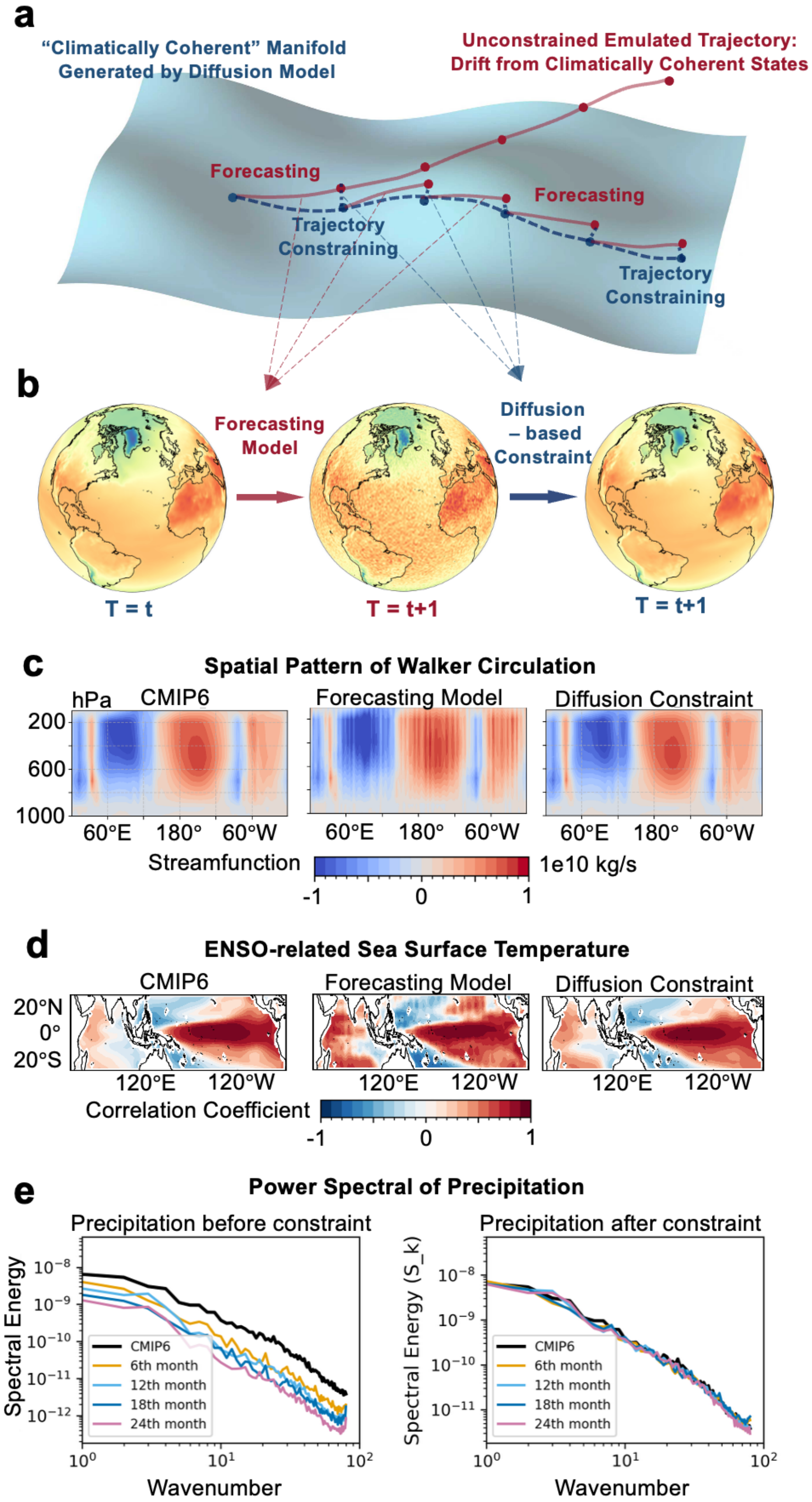

a
“Climatically Coherent” Manifold Generated by Diffusion Model
Unconstrained Emulated Trajectory: Drift from Climatically Coherent States
Forecasting
Trajectory Constraining
Forecasting
Trajectory Constraining
b
Forecasting Model
Diffusion – based Constraint
T = t
T = t+1
T = t+1
c
Spatial Pattern of Walker Circulation
hPa
CMIP6
Forecasting Model
Diffusion Constraint
200
600
1000
60°E 180° 60°W
60°E 180° 60°W
60°E 180° 60°W
Streamfunction
1e10 kg/s
-1 0 1
d
ENSO-related Sea Surface Temperature
CMIP6
Forecasting Model
Diffusion Constraint
20°N
0°
20°S
120°E 120°W
120°E 120°W
120°E 120°W
Correlation Coefficient
-1 0 1
e
Power Spectral of Precipitation
Precipitation before constraint
Spectral Energy
$10^{-8}$
$10^{-9}$
$10^{-10}$
$10^{-11}$
$10^{-12}$
CMIP6
6th month
12th month
18th month
24th month
$10^0$ $10^1$ $10^2$
Wavenumber
Precipitation after constraint
Spectral Energy (S_k)
$10^{-8}$
$10^{-9}$
$10^{-10}$
$10^{-11}$
CMIP6
6th month
12th month
18th month
24th month
$10^0$ $10^1$ $10^2$
Wavenumber

**Fig. 1 | Model architecture.** Schematic illustration of the hybrid framework coupling a diffusion-based generative model with a transformer-based forecasting model (**a, b**). The diffusion model captures the distribution of climatically coherent states — as a constrained manifold within the high-dimensional model state-space — represented by the blue manifold in **a**. Starting from a climatically coherent initial condition (blue dots in **a**), the transformer-based forecasting model advances the system one step forward in time, but accumulates errors that cause trajectories (red curves in **a**) to drift slightly away from the manifold. The diffusion-based constraint corrects this small error by projecting these trajectories back onto the manifold at each step, ensuring predictions remain within the distribution of climatically coherent states. Repeating this predict–constrain cycle (**b**) yields a climate trajectory that remains climatically coherent (blue dashed curve in **a**). **c–e**, Comparison of climate fields produced by the forecasting model alone versus the coupled forecasting–diffusion framework, showing improvements in the spatial structure of the Walker Circulation (**c**), ENSO-related tropical SST patterns (**d**), and the spatial power spectrum of precipitation (**e**). **c**, Spatial patterns of the Walker Circulation: the CMIP6 reference state (left), the forecasting model prediction at a lead time of 6 months (middle), and the pattern after diffusion-based refinement (right). d, as in c, but for the spatial correlation field between sea surface temperature (SST) and the Niño 3.4 index. **e**, Power spectra of precipitation fields. The left panel shows predictions from the forecasting model at lead times of 6 (orange), 12 (light blue), 18 (dark blue), and 24 (magenta) months, compared with the CMIP6 reference (black). The right panel shows the corresponding power spectra after diffusion-based refinement. Collectively, these results confirm that the predict–constrain framework corrects autoregressive error accumulation, ensuring climatically coherent emulation across multiple climate fields.

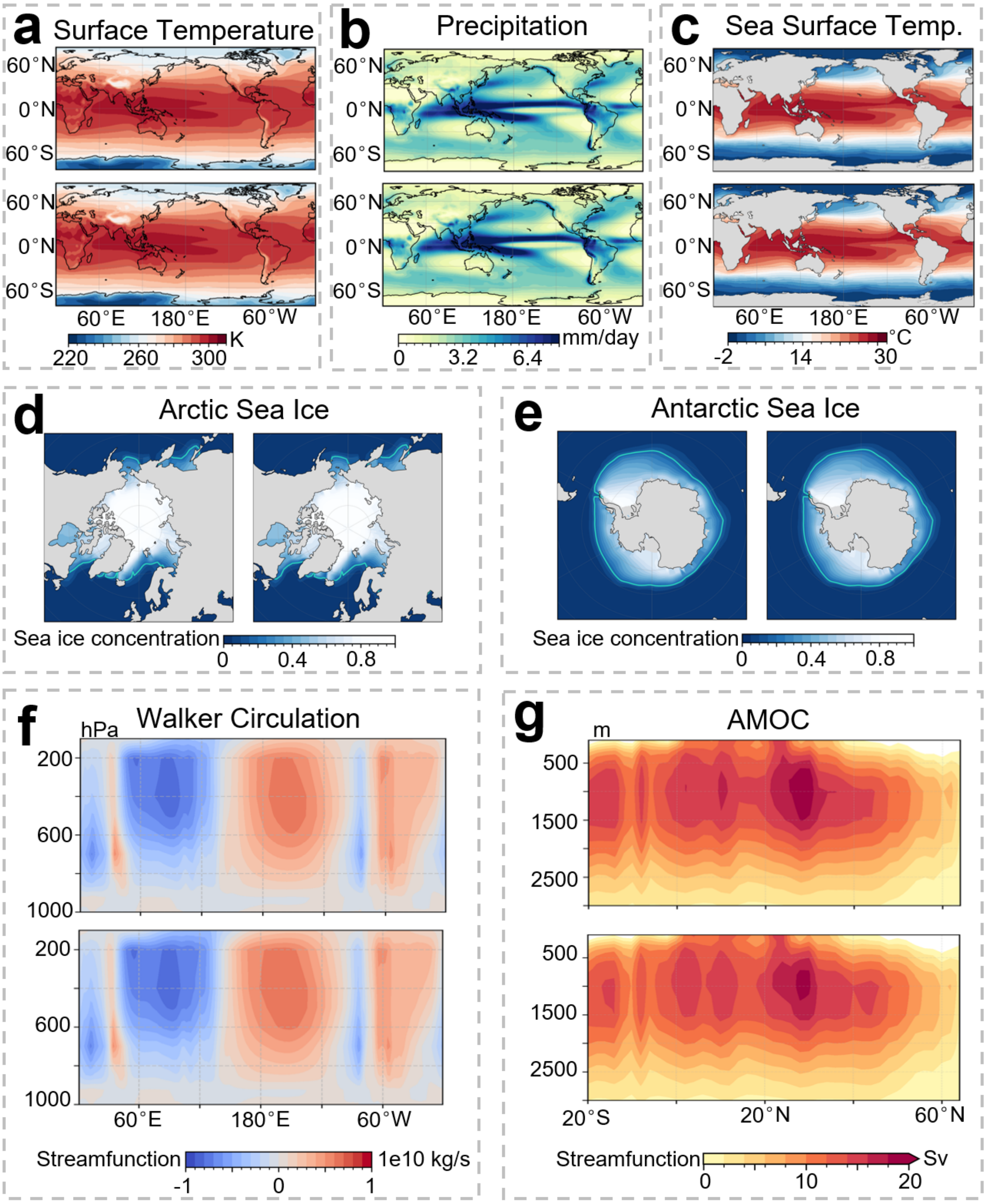

**Fig. 2 | Emulation of atmospheric, oceanic, and sea ice climatology.** All variables represent annual mean states averaged over the historical test period (1980–2014), comparing the CMIP6 multi-model mean with the AI emulator. **a–c**, Global spatial patterns of near-surface air temperature (K) (**a**), precipitation (mm $day^{-1}$) (**b**), and sea surface temperature (°C) (**c**). For these panels, the top and bottom maps display the CMIP6 reference and the emulated results, respectively. **d**, **e**, Sea-ice concentration in the Arctic (d) and Antarctic (e), with CMIP6 and emulator results shown on the left and right, respectively. Cyan contours indicate the 15% concentration threshold denoting the sea-ice edge. **f**, Zonal mass streamfunction of the equatorial Walker Circulation (averaged over 5°S–5°N; $10^{10}$ kg $s^{-1}$), with top and bottom subpanels corresponding to

CMIP6 and the emulator. **g**, Meridional overturning streamfunction of the Atlantic Meridional Overturning Circulation (AMOC; Sv) as a function of latitude and depth (top: CMIP6; bottom: emulator). The emulator accurately reproduces not only surface climatology and polar ice distributions, but also large-scale dynamical circulations, demonstrating that it has learned the fundamental three-dimensional spatial structures governing the climate system.

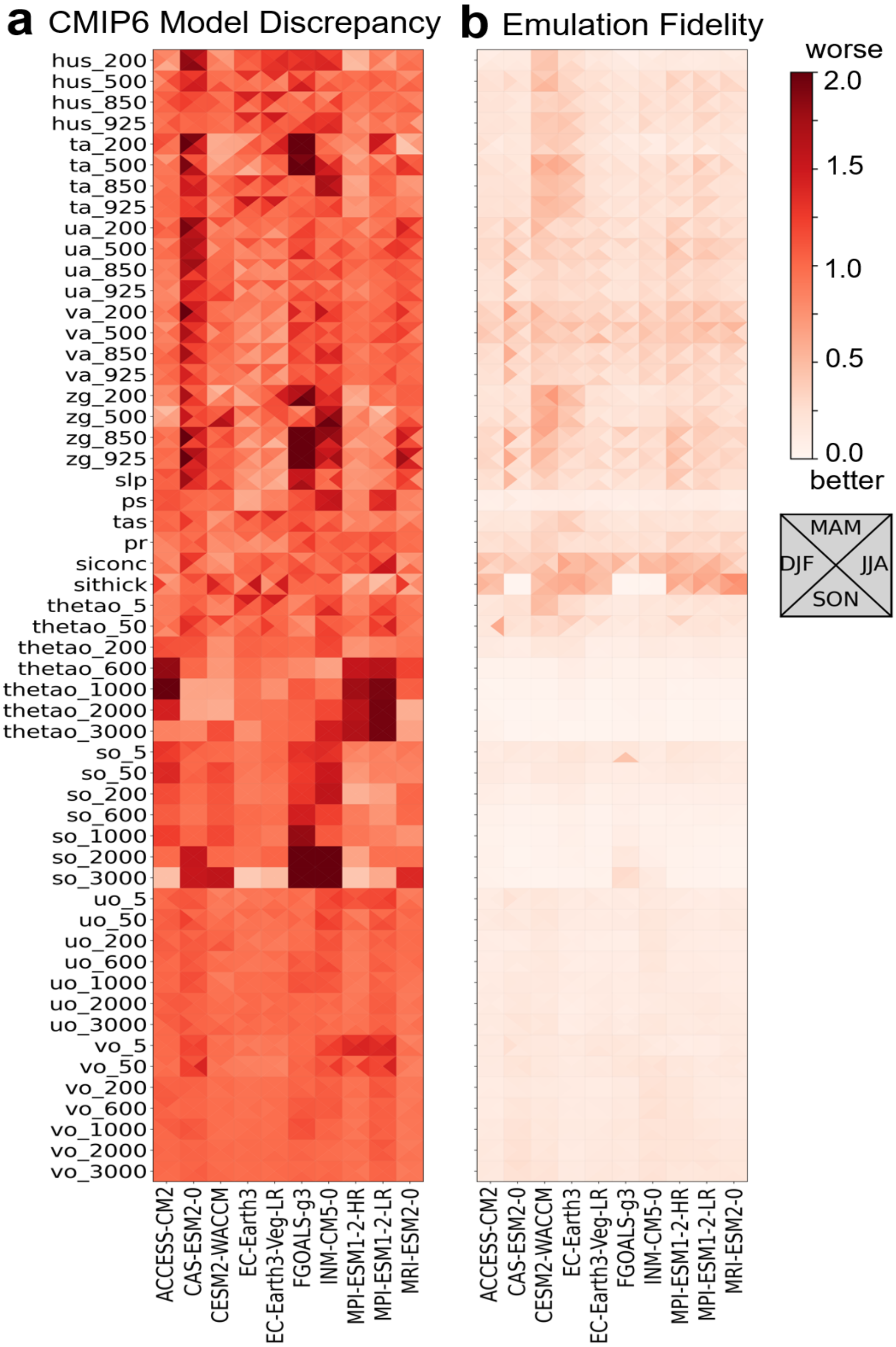

**Fig. 3 | Quantification of emulation fidelity against CMIP6 models. a,** Normalized Root Mean Square Error (RMSE) of the 10 CMIP6 models, representing the intrinsic climatological discrepancy of each model relative to reanalysis data. RMSE values are normalized by the CMIP6 ensemble median error for each variable (where 1.0 equals the median); lighter shading indicates lower RMSE (better performance) and darker red shading indicates higher RMSE. The evaluated variables (y-axis) encompass surface metrics (sea-level pressure, slp; surface pressure, ps; near-surface air temperature, tas; precipitation, pr), alongside vertical profiles for the atmosphere (200–925 hPa: specific humidity, hus; air temperature, ta; zonal/meridional winds, ua/va; geopotential height, zg) and ocean (5–3,000 m: potential temperature, thetao; salinity, so; zonal/meridional currents, uo/vo). Each grid cell is diagonally divided into four

segments denoting seasonal performance: top (March–May, MAM), right (June–August, JJA), bottom (September–November, SON), and left (December–February, DJF). **b**, Fidelity of the emulated results, measured as the normalized RMSE between the AI emulator and each target CMIP6 model. Values are normalized by the same baseline used in a to facilitate direct comparison (**a**). The emulation error (**b**) is consistently low and substantially smaller than the intrinsic discrepancy between the physical models and reanalysis (**a**), and the emulator preserves distinct inter-model structural differences across all variables and seasons rather than collapsing toward the multi-model mean. These results confirm that the emulator accurately reproduces the climatological states of all evaluated variables across the atmosphere, ocean, and cryosphere for each individual CMIP6 model and for each vertical level.

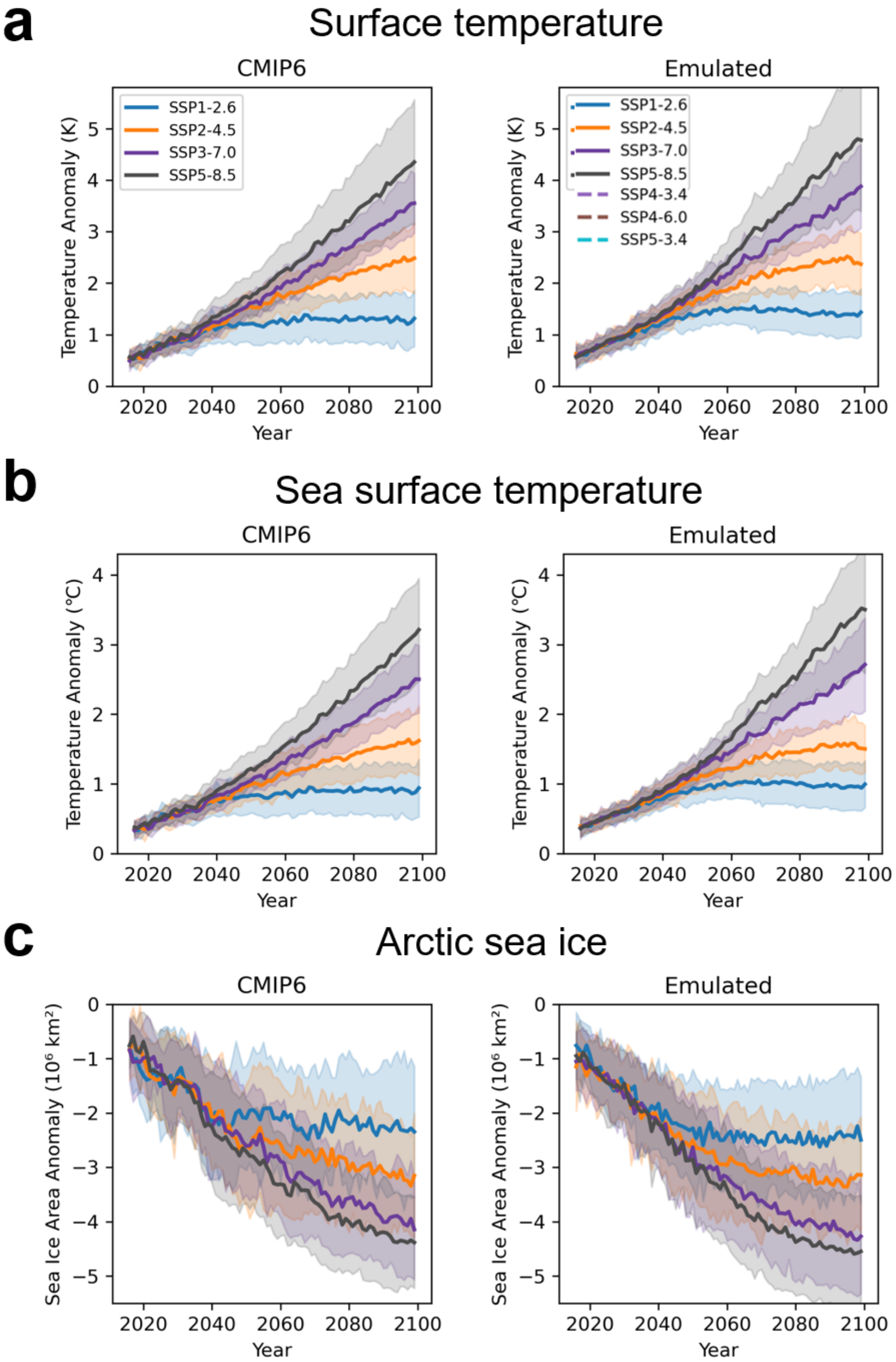

**Fig. 4 | Emulation of twenty-first-century climate projections across diverse forcing scenarios. a–c,** Time series of projected anomalies relative to the 1980–2014 climatology for global mean surface temperature (K) (**a**), global mean sea surface temperature (°C) (**b**), and Arctic summer (June–July–August) sea ice area ($10^6$ km$^2$) (**c**). In each panel, the left and right columns display the CMIP6 multi-model ensemble and the emulated results, respectively. Solid lines denote the multi-model mean for standard Shared Socioeconomic Pathways (SSPs), while the shaded regions represent the inter-model spread (defined as ±1 standard deviation), reflecting structural uncertainties across the 10 CMIP6 models. The emulator captures both the magnitude of climate responses and the inter-model spread across all intermediate and novel pathways, demonstrating robust generalization to unseen forcing trajectories despite being trained only on SSP1-2.6 and SSP5-8.5 scenarios.

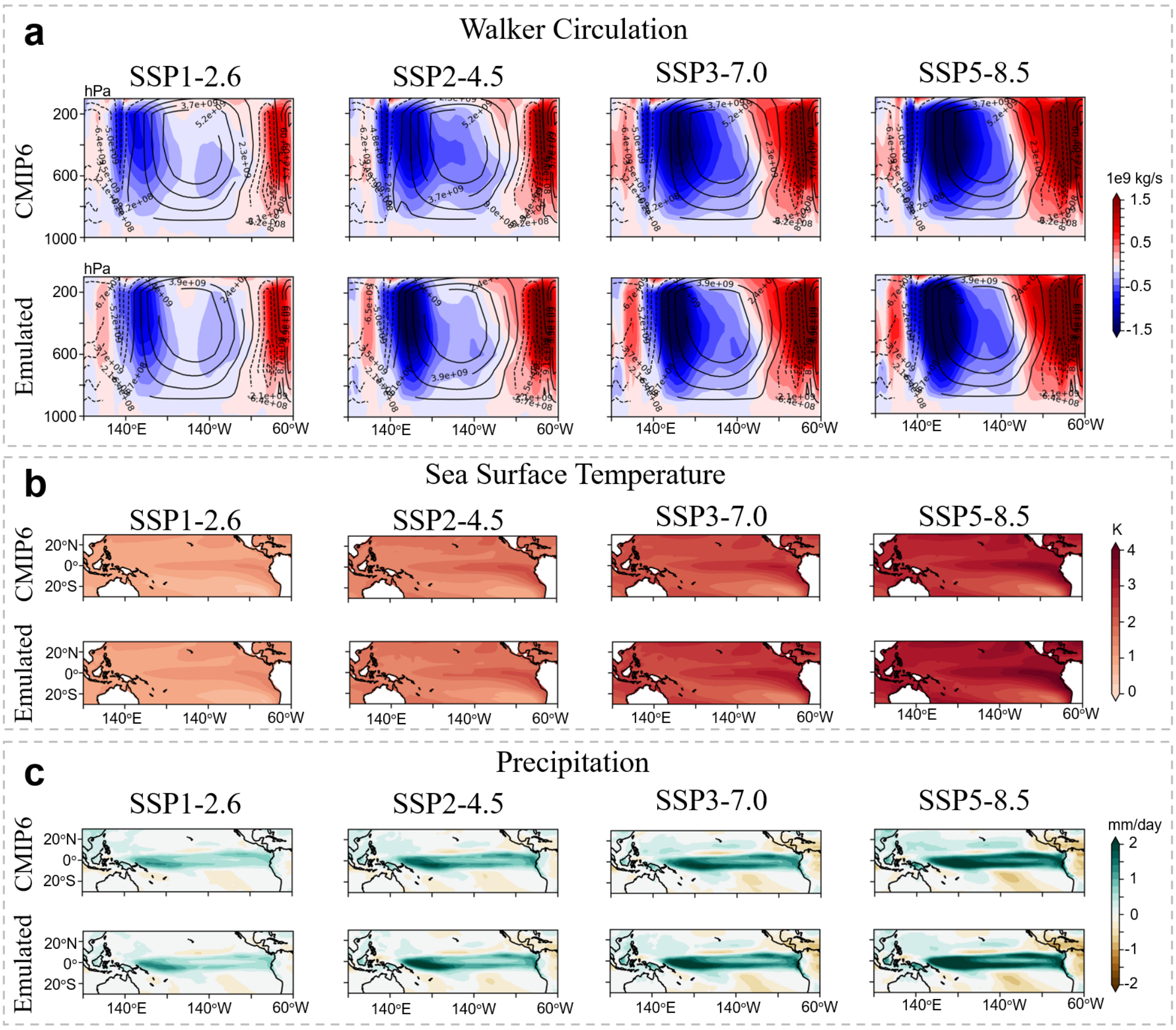

**Fig. 5 | Projected weakening of the Walker Circulation and associated atmospheric and oceanic changes in the tropical Pacific, compared between CMIP6 and the emulator.** All panels display projected changes (2070–2099 mean minus 1980–2014 climatology) across four Shared Socioeconomic Pathways (SSP1-2.6, SSP2-4.5, SSP3-7.0, and SSP5-8.5; columns). For each variable, the top and bottom rows compare the CMIP6 multi-model mean and the AI emulator, respectively. **a**, Changes in the zonal mass streamfunction ($10^9$ kg $s^{-1}$) of the Walker Circulation, averaged meridionally over 5°S–5°N. Color shading denotes the projected anomaly. Black contours represent the historical climatology, with solid and dashed lines indicating clockwise and counter-clockwise overturning cells, respectively. Negative anomalies (blue shading) overlying the positive climatological main cell signify a robust, forcing-dependent weakening of the circulation. **b**, Projected changes in annual mean sea surface temperature (K). The emulator accurately replicates the projected El Niño-like warming pattern, characterized by amplified warming in the eastern equatorial Pacific that reduces the zonal SST gradient. **c**, Projected changes in precipitation rate (mm $day^{-1}$). Positive (green) and negative (brown) anomalies highlight enhanced tropical convection over the equatorial Pacific and an eastward shift of the convective center. These results demonstrate that the emulator captures the physical coupling among Walker Circulation slowdown, SST gradient modulation, and precipitation redistribution across all emission scenarios.

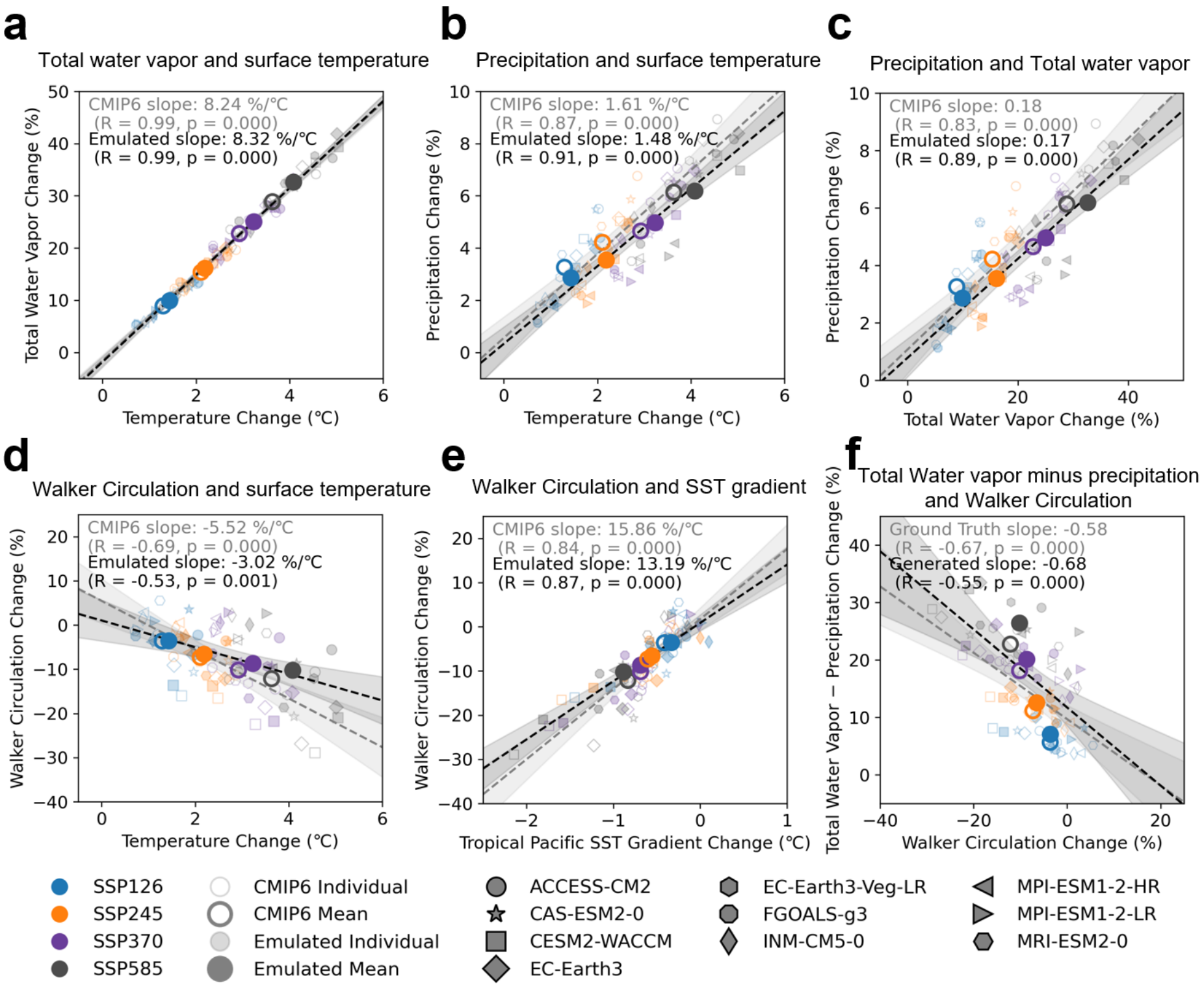

**Fig. 6 | Physical relationships and mechanisms associated with future Walker circulation changes.** Scatter plots illustrating the relationships among key climate response variables. Across all panels, marker colors denote the four Shared Socioeconomic Pathways (SSPs), and shapes represent individual climate models. Faded hollow and solid markers indicate individual CMIP6 reference data and emulated results, respectively, while large circles denote the corresponding multi-model ensemble means for each scenario. Dashed (CMIP6) and solid (emulator) lines show linear regression fits, with shading indicating 95% confidence intervals. Annotated statistics provide the regression slope, Pearson correlation coefficient (R), and p-value. **a–c**, thermodynamic scaling: relative changes in global total water vapor versus global mean surface temperature (**a**), precipitation versus surface temperature (**b**), and precipitation versus water vapor (**c**). The emulator reproduces fundamental physical constraints, including the theoretical Clausius-Clapeyron scaling (~8% $K^{-1}$) and the energetic constraint on hydrological sensitivity (~1.5% $K^{-1}$). **d, e**, Relationships associated with Walker circulation weakening: relative change in Walker circulation strength against global mean surface warming (**d**) and the tropical Pacific zonal SST gradient anomaly (defined as western [120°E–160°E, 5°S–5°N] minus eastern [150°W–90°W, 5°S–5°N] Pacific SST change) (**e**). **f**, The thermodynamic imbalance (difference between global water vapor and precipitation relative increases) against the relative change in Walker circulation strength. The close agreement with CMIP6 suggests that the emulator, by learning from CMIP6 models, has captured the physical relationships governing circulation changes. These relationships demonstrate that the emulated circulation slowdown is governed by the thermodynamic imbalance between water vapor and precipitation increases, and is strongly modulated by the spatial evolution of the tropical Pacific SST gradient.

# Extended Data Tables

**Extended Data Table 1 | CMIP6 models emulated by the AI framework and their spatial resolutions.** The table lists the 10 diverse Earth system models from the Coupled Model Intercomparison Project Phase 6 (CMIP6) archive that serve as the target references for the emulator. The native atmospheric grid configurations for each model are provided, including both longitudinal and latitudinal resolutions (in degrees).

| | Model name | Longitudinal resolution (°) | Latitudinal resolution (°) |
| --- | --- | --- | --- |
| 1 | ACCESS-CM2 | 1.88 | 1.25 |
| 2 | CAS-ESM2-0 | 1.41 | 1.42 |
| 3 | CESM2-WACCM | 1.25 | 0.94 |
| 4 | EC-Earth3 | 0.70 | 0.70 |
| 5 | EC-Earth3-Veg-LR | 0.70 | 0.70 |
| 6 | FGOALS-g3 | 2.00 | 5.18 |
| 7 | INM-CM5-0 | 2.00 | 1.50 |
| 8 | MPI-ESM1-2-HR | 0.94 | 0.93 |
| 9 | MPI-ESM1-2-LR | 1.88 | 1.85 |
| 10 | MRI-ESM2-0 | 1.12 | 1.11 |

**Extended Data Table 2 | Spatial correlation of climatological mean fields between the CMIP6 reference and the AI emulator.** Values represent the spatial Pearson correlation coefficients calculated over the historical test period (1980–2014). Evaluated fields include near-surface air temperature (TAS), sea surface temperature (SST), precipitation (PR), sea-ice concentration (SIC) for both Arctic and Antarctic regions, Walker Circulation (WC), and the Atlantic Meridional Overturning Circulation (AMOC). The first 10 rows display the correlations for individual CMIP6 model emulations, while the bottom row (MMM) indicates the correlation between the CMIP6 multi-model mean and the emulated multi-model mean. The consistently high coefficients (typically >0.99) validate the emulator's exceptional fidelity in preserving the spatial structures of both surface patterns and large-scale dynamical circulations across diverse model formulations.

| | TAS | SST | PR | SIC(Arctic) | SIC(Antarctic) | WC | AMOC |
|---|---|---|---|---|---|---|---|
| ACCESS-CM2 | 0.9999 | 0.9999 | 0.9963 | 0.9970 | 0.9952 | 0.9981 | 0.9962 |
| CAS-ESM2-0 | 0.9999 | 0.9999 | 0.9953 | 0.9984 | 0.9984 | 0.9867 | 0.9937 |
| CESM2-WACCM | 0.9999 | 0.9997 | 0.9855 | 0.9880 | 0.9936 | 0.9799 | 0.9803 |
| EC-Earth3 | 0.9995 | 0.9997 | 0.9954 | 0.9784 | 0.9731 | 0.9950 | 0.9968 |
| EC-Earth3-Veg-LR | 0.9998 | 0.9998 | 0.9946 | 0.9910 | 0.9916 | 0.9870 | 0.9927 |
| FGOALS-g3 | 0.9999 | 0.9999 | 0.9965 | 0.9937 | 0.9942 | 0.9965 | 0.9949 |
| INM-CM5-0 | 0.9998 | 0.9998 | 0.9957 | 0.9950 | 0.9916 | 0.9966 | 0.9761 |
| MPI-ESM1-2-HR | 0.9998 | 0.9998 | 0.9922 | 0.9960 | 0.9900 | 0.9895 | 0.9853 |
| MPI-ESM1-2-LR | 0.9998 | 0.9998 | 0.9959 | 0.9963 | 0.9878 | 0.9968 | 0.9897 |
| MRI-ESM2-0 | 0.9998 | 0.9998 | 0.9924 | 0.9973 | 0.9938 | 0.9890 | 0.9964 |
| **MMM** | 1.0000 | 0.9999 | 0.9984 | 0.9980 | 0.9982 | 0.9973 | 0.9970 |

# Extended Data Figures

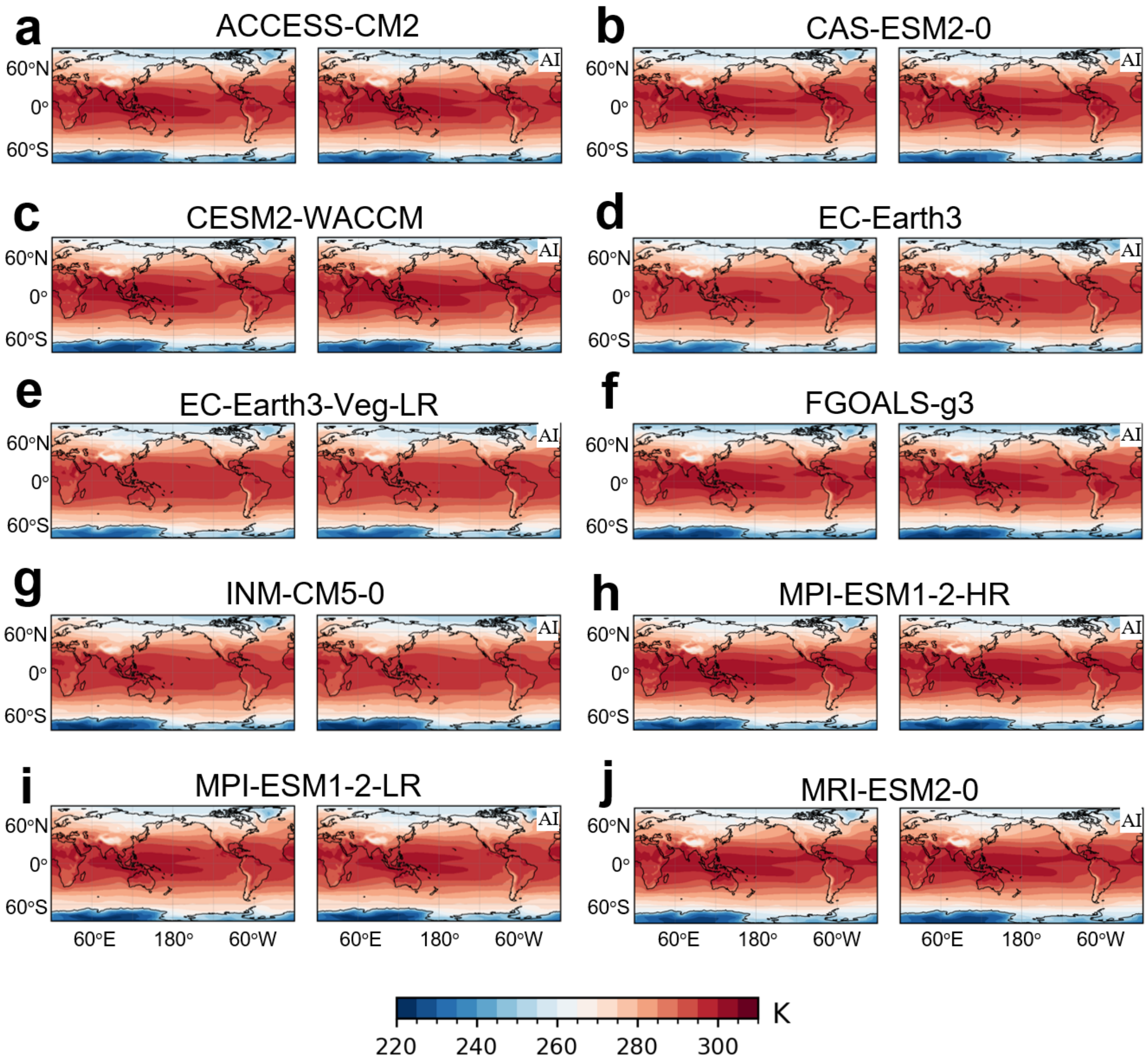

**Extended Data Fig. 1 | Emulation of surface temperature climatology across individual CMIP6 models.** Spatial patterns of annual mean near-surface air temperature (K) averaged over the historical test period (1980–2014). In each panel (**a–j**), the left map displays the CMIP6 reference and the right map displays the AI-emulated result. The evaluated models are ACCESS-CM2 (**a**), CAS-ESM2-0 (**b**), CESM2-WACCM (**c**), EC-Earth3 (**d**), EC-Earth3-Veg-LR (**e**), FGOALS-g3 (**f**), INM-CM5-0 (**g**), MPI-ESM1-2-HR (**h**), MPI-ESM1-2-LR (**i**), and MRI-ESM2-0 (**j**).

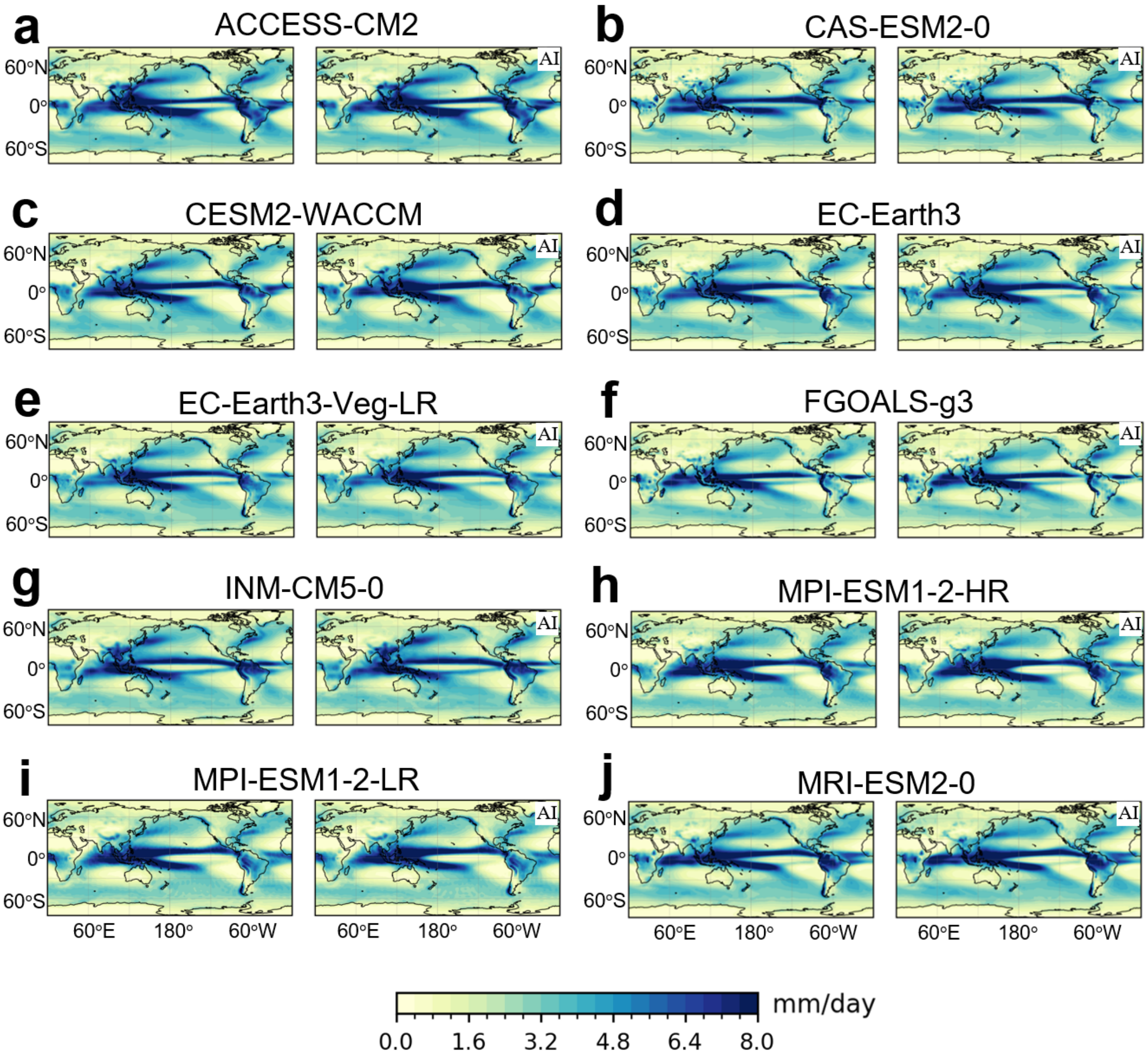

**Extended Data Fig. 2 | Emulation of precipitation climatology across individual CMIP6 models.** Spatial patterns of annual mean precipitation rate (mm $day^{-1}$) averaged over the historical test period (1980–2014). In each panel (**a–j**), the left map displays the CMIP6 reference and the right map displays the AI-emulated result. The evaluated models are ACCESS-CM2 (**a**), CAS-ESM2-0 (**b**), CESM2-WACCM (**c**), EC-Earth3 (**d**), EC-Earth3-Veg-LR (**e**), FGOALS-g3 (**f**), INM-CM5-0 (**g**), MPI-ESM1-2-HR (**h**), MPI-ESM1-2-LR (**i**), and MRI-ESM2-0 (**j**). Notably, the emulator faithfully replicates the distinct precipitation distributions of each parent model, including model-specific structural biases such as the double-Intertropical Convergence Zone (ITCZ) problem in the tropical Pacific.

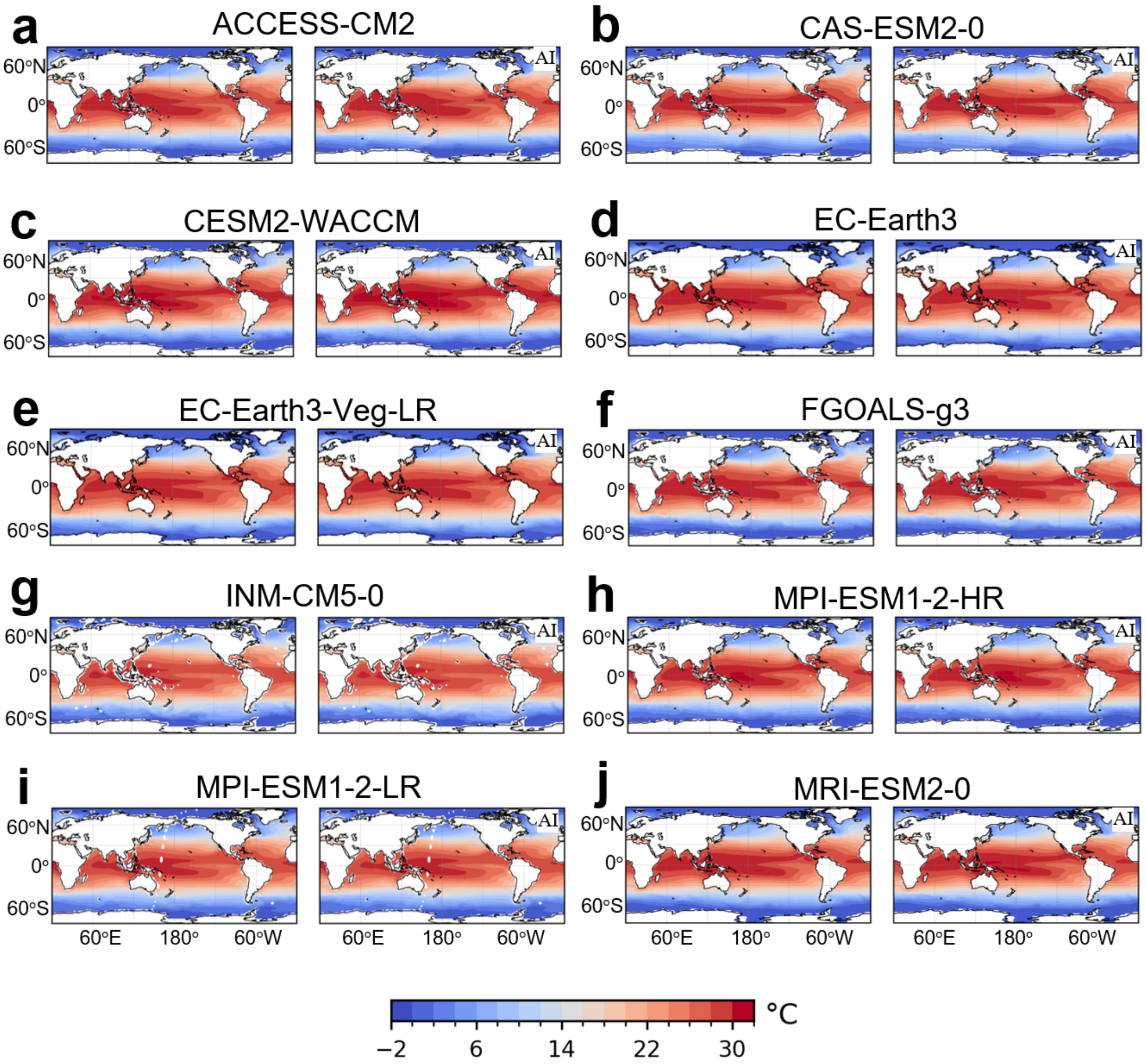

**Extended Data Fig. 3 | Emulation of sea surface temperature climatology across individual CMIP6 models.** Spatial patterns of annual mean sea surface temperature (°C) averaged over the historical test period (1980–2014). In each panel (**a–j**), the left map displays the CMIP6 reference and the right map displays the AI-emulated result. The evaluated models are ACCESS-CM2 (**a**), CAS-ESM2-0 (**b**), CESM2-WACCM (**c**), EC-Earth3 (**d**), EC-Earth3-Veg-LR (**e**), FGOALS-g3 (**f**), INM-CM5-0 (**g**), MPI-ESM1-2-HR (**h**), MPI-ESM1-2-LR (**i**), and MRI-ESM2-0 (**j**).

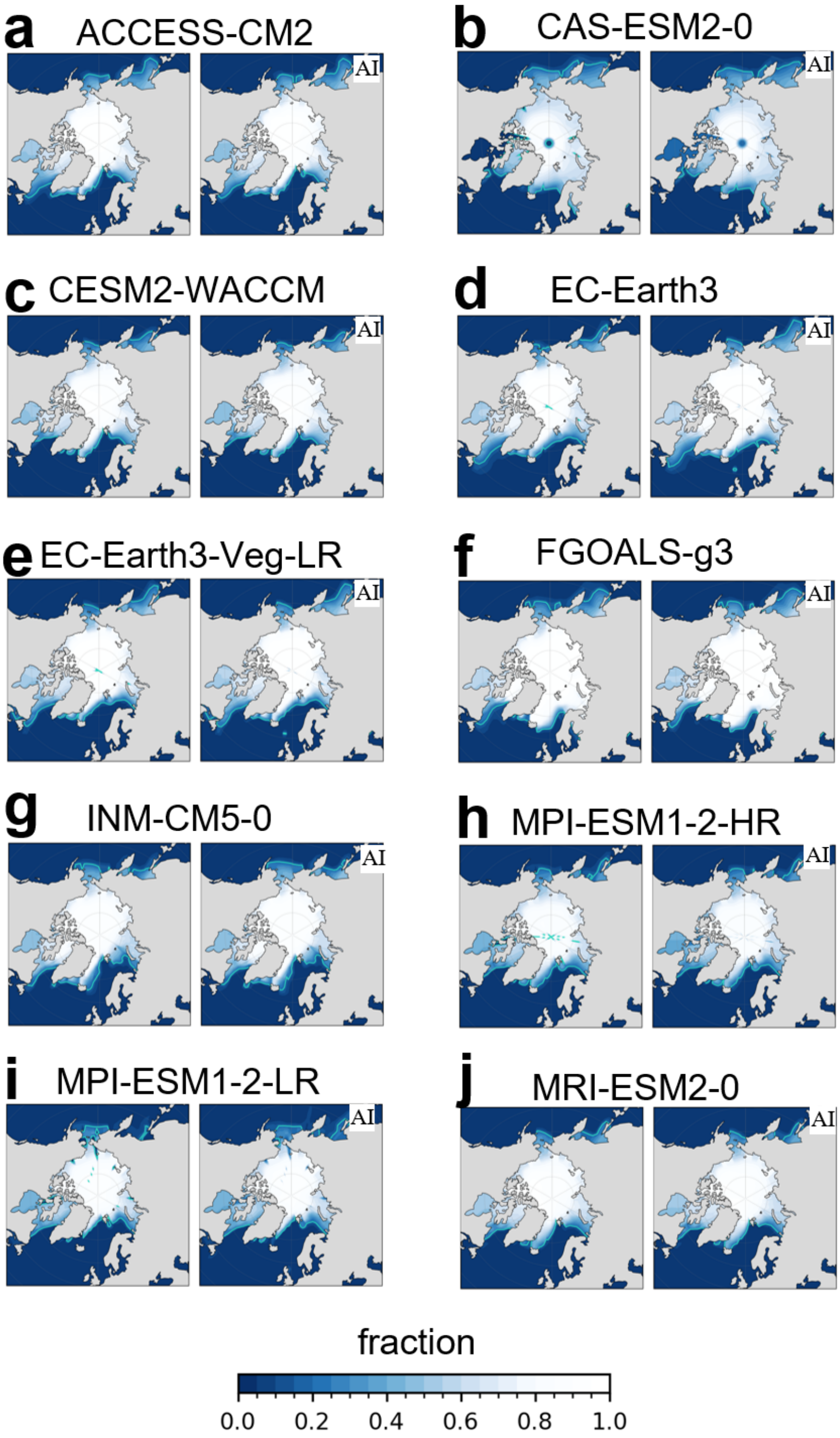

**Extended Data Fig. 4 | Emulation of Arctic sea-ice concentration climatology across individual CMIP6 models.** Spatial patterns of annual mean Arctic sea-ice concentration (fraction) averaged over the historical test period (1980–2014). In each panel (**a–j**), the left map displays the CMIP6 reference and the right map displays the AI-emulated result. The evaluated models are ACCESS-CM2 (**a**), CAS-ESM2-0 (**b**), CESM2-WACCM (**c**), EC-Earth3 (**d**), EC-Earth3-Veg-LR (**e**), FGOALS-g3 (**f**), INM-CM5-0 (**g**), MPI-ESM1-2-HR (**h**), MPI-ESM1-2-LR (**i**), and MRI-ESM2-0 (**j**). Cyan contours indicate the 0.15 fraction (15%) concentration threshold denoting the sea-ice edge.

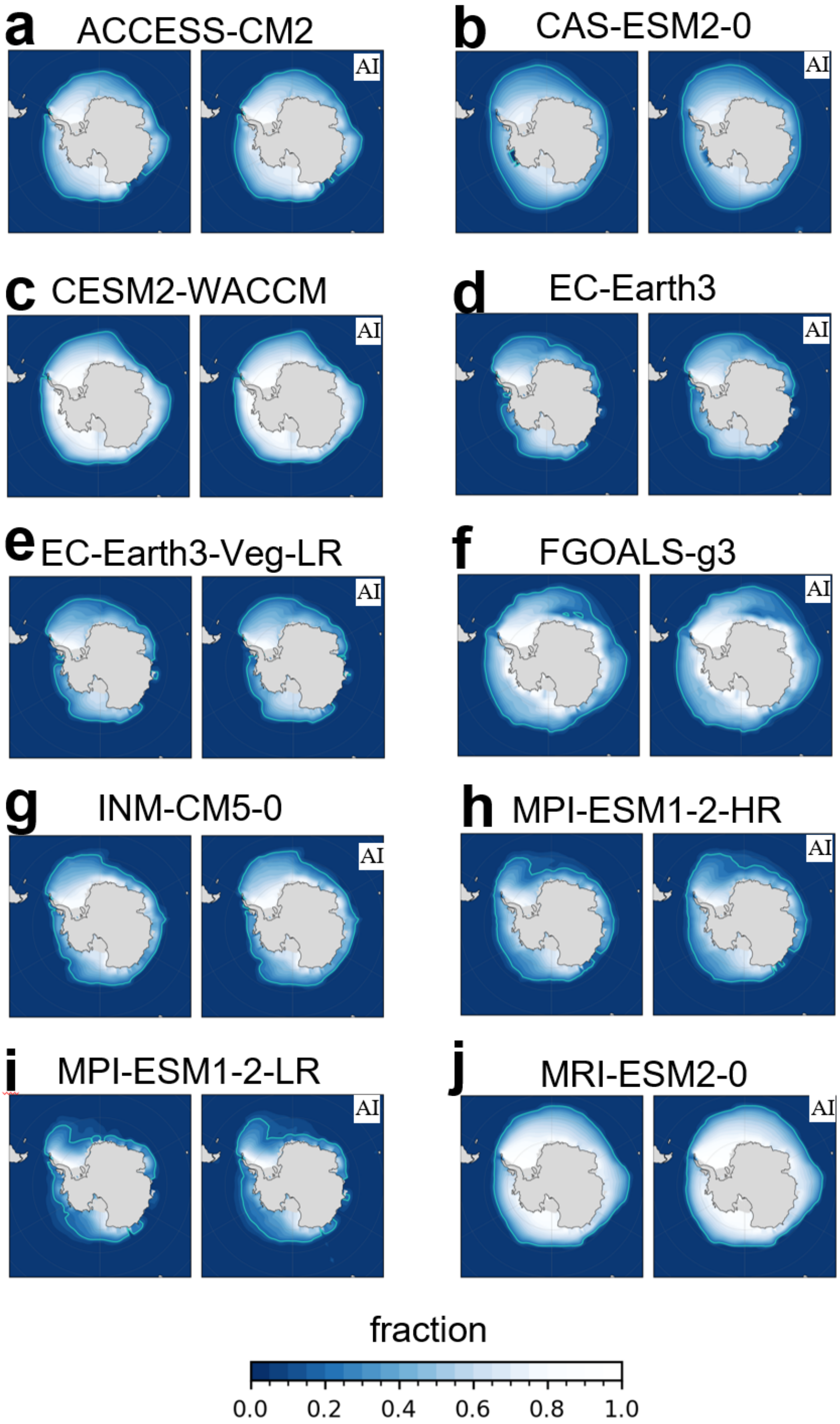

**Extended Data Fig. 5 | Emulation of Antarctic sea-ice concentration climatology across individual CMIP6 models.** Spatial patterns of annual mean Antarctic sea-ice concentration (fraction) averaged over the historical test period (1980–2014). In each panel (a–j), the left map displays the CMIP6 reference and the right map displays the AI-emulated result. The evaluated models are ACCESS-CM2 (**a**), CAS-ESM2-0 (**b**), CESM2-WACCM (**c**), EC-Earth3 (**d**), EC-Earth3-Veg-LR (**e**), FGOALS-g3 (**f**), INM-CM5-0 (**g**), MPI-ESM1-2-HR (**h**), MPI-ESM1-2-LR (**i**), and MRI-ESM2-0 (**j**). Cyan contours indicate the 0.15 fraction (15%) concentration threshold denoting the sea-ice edge.

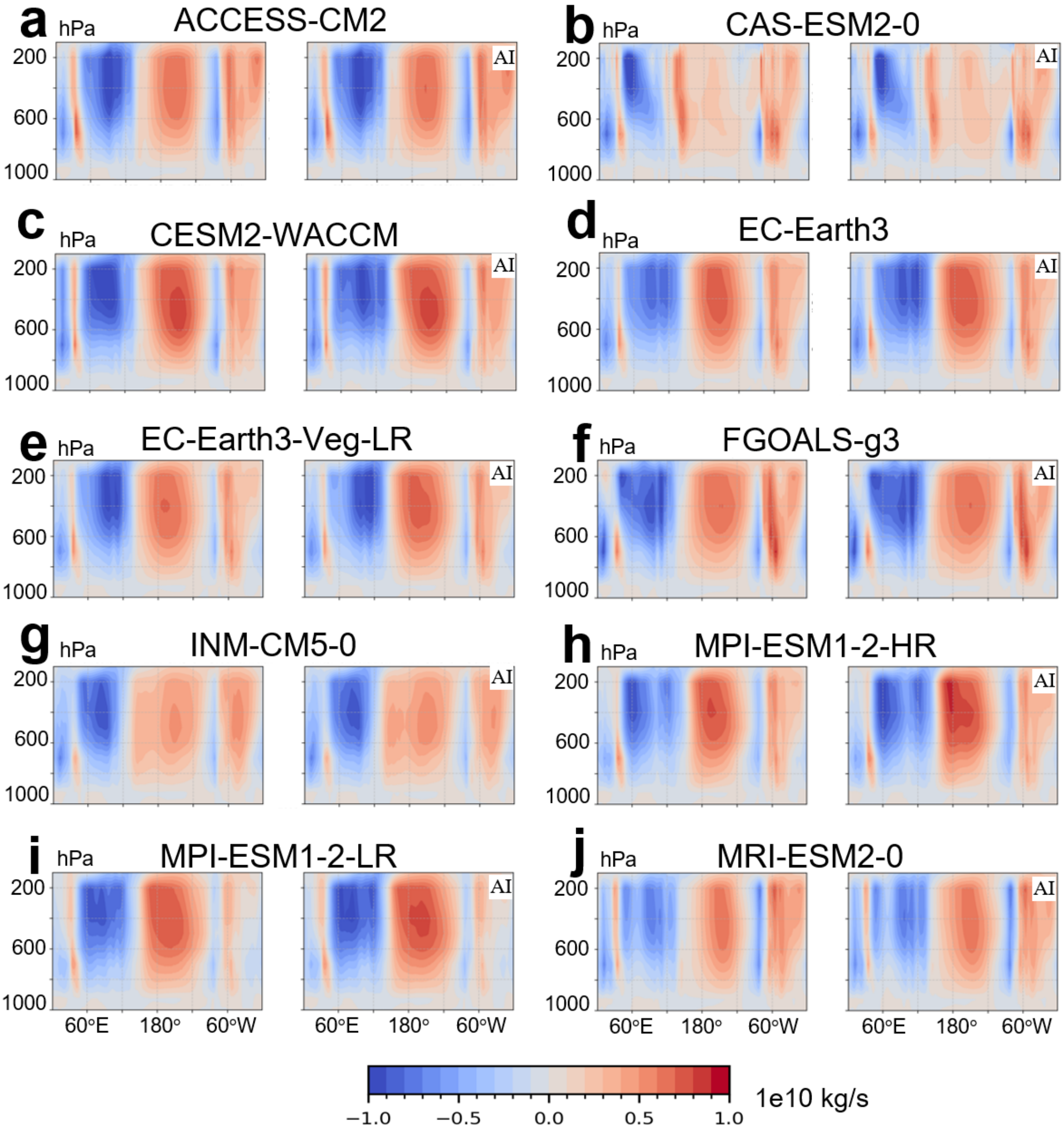

**Extended Data Fig. 6 | Comparison of Walker Circulation streamfunction climatology reproduction across CMIP6 models. a,** Annual mean Walker Circulation streamfunction from ACCESS-CM2 model. The left and right sub-panels display the ground truth and the emulated result, respectively. **b－j,** As in a, but for other individual CMIP6 models: CAS-ESM2-0 (b), CESM2-WACCM (c), EC-Earth3 (d), EC-Earth3-Veg-LR (e), FGOALS-g3 (f), INM-CM5-0 (g), MPI-ESM1-2-HR (h), MPI-ESM1-2-LR (i) and MRI-ESM2-0 (j). The emulator consistently reproduces the diverse spatial patterns and strength unique to each parent model.

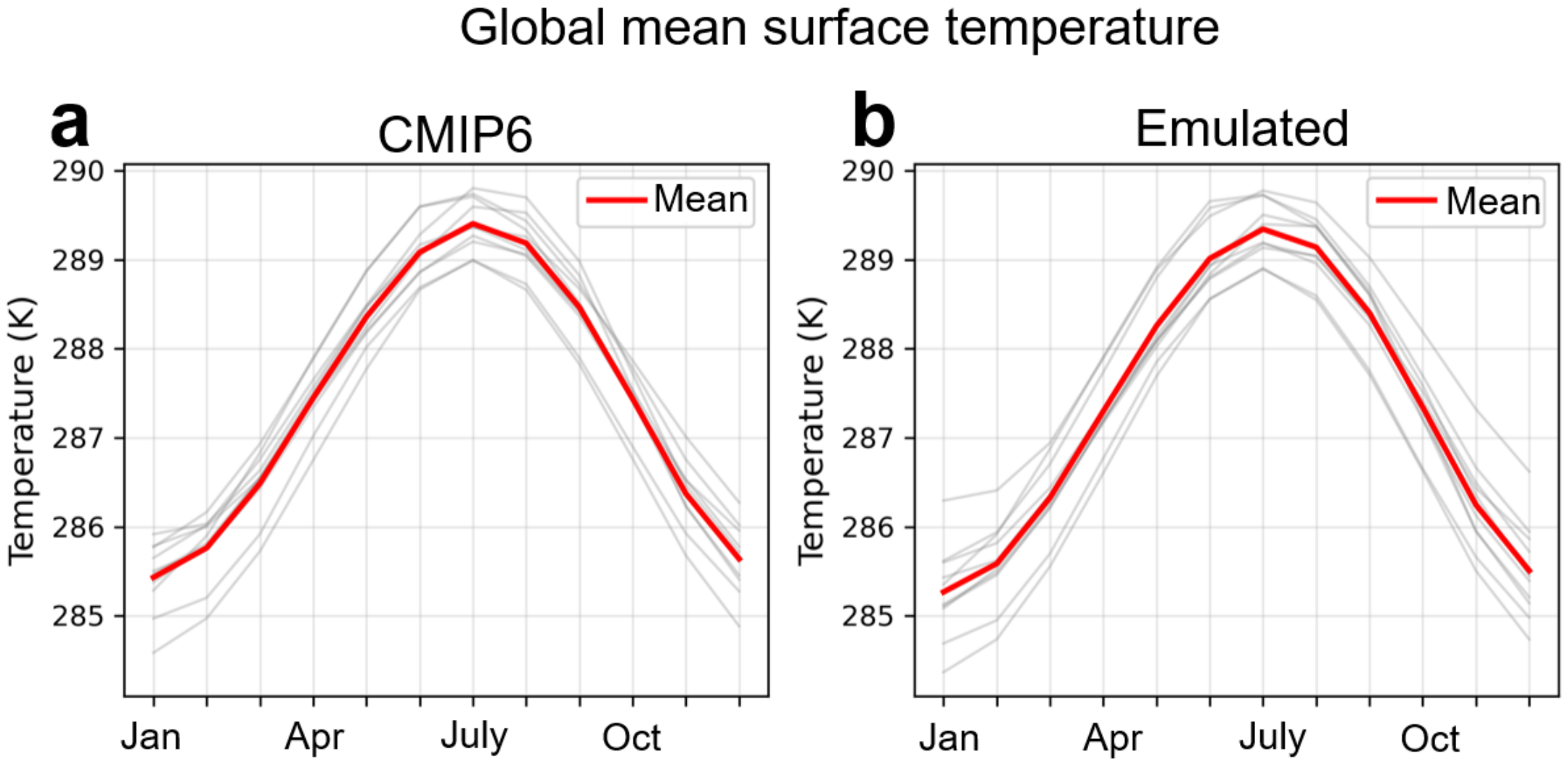

**Extended Data Fig. 7 | Emulation of the global mean surface temperature seasonal cycle.** Climatological seasonal cycle of global mean near-surface air temperature (K) evaluated over the historical test period (1980–2014). **a, b**, Results for the CMIP6 reference (**a**) and the AI emulator (**b**). Thin grey lines represent the individual seasonal trajectories of the 10 evaluated models, illustrating the inter-model spread. The thick red line denotes the multi-model ensemble mean. The emulated results successfully capture both the amplitude and phase of the seasonal cycle, while rigorously preserving the structural spread among individual CMIP6 models.

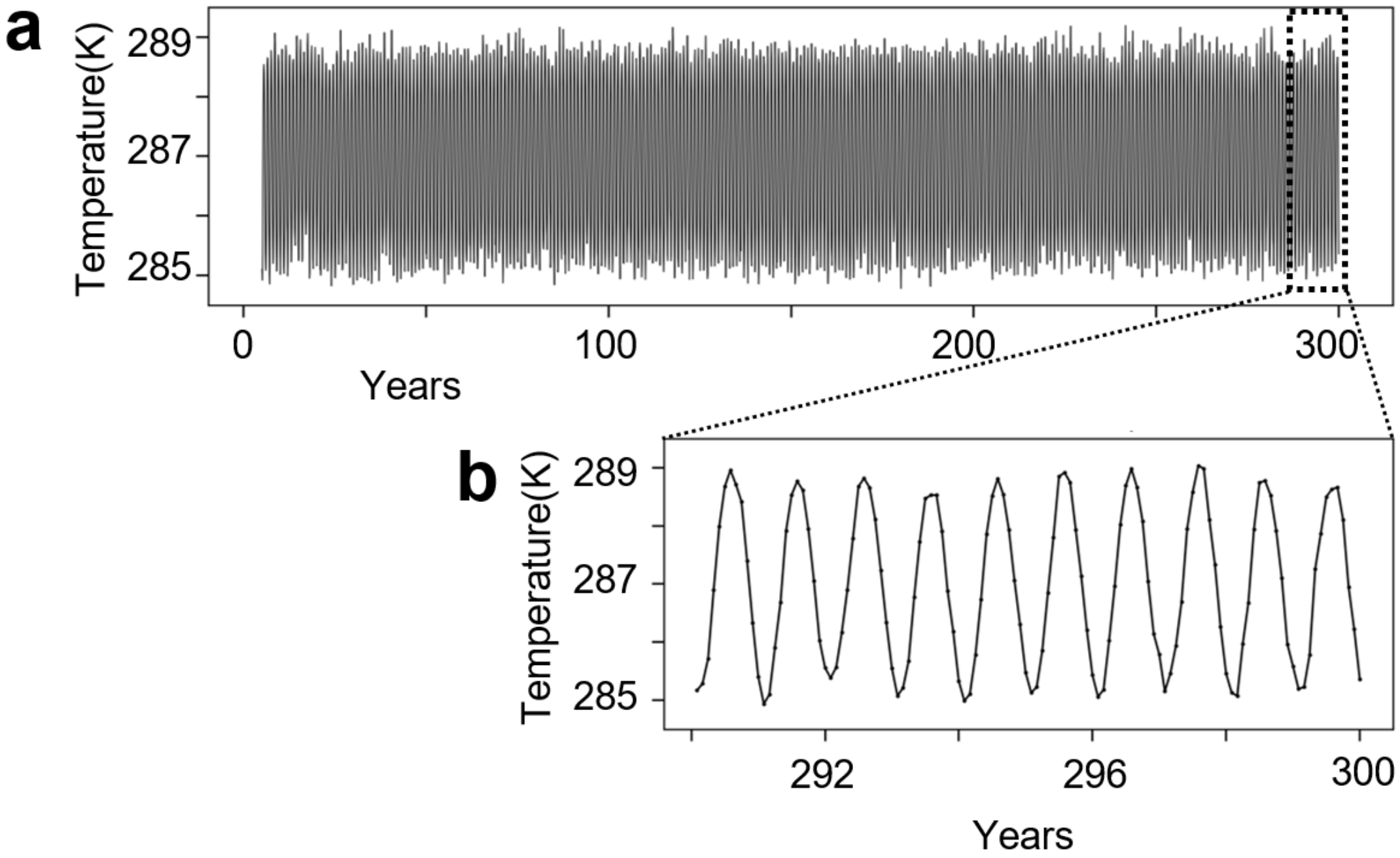

**Extended Data Fig. 8 | Long-term integration stability of the AI emulator. a,** Time series of global mean near-surface air temperature (K) generated during a continuous 300-year autoregressive rollout. **b**, Zoomed-in view of the final decade (years 290–300) corresponding to the dashed black box in **a**. The stable trajectory demonstrates the framework's exceptional capability to maintain long-term physical consistency without climate drift over centennial timescales.

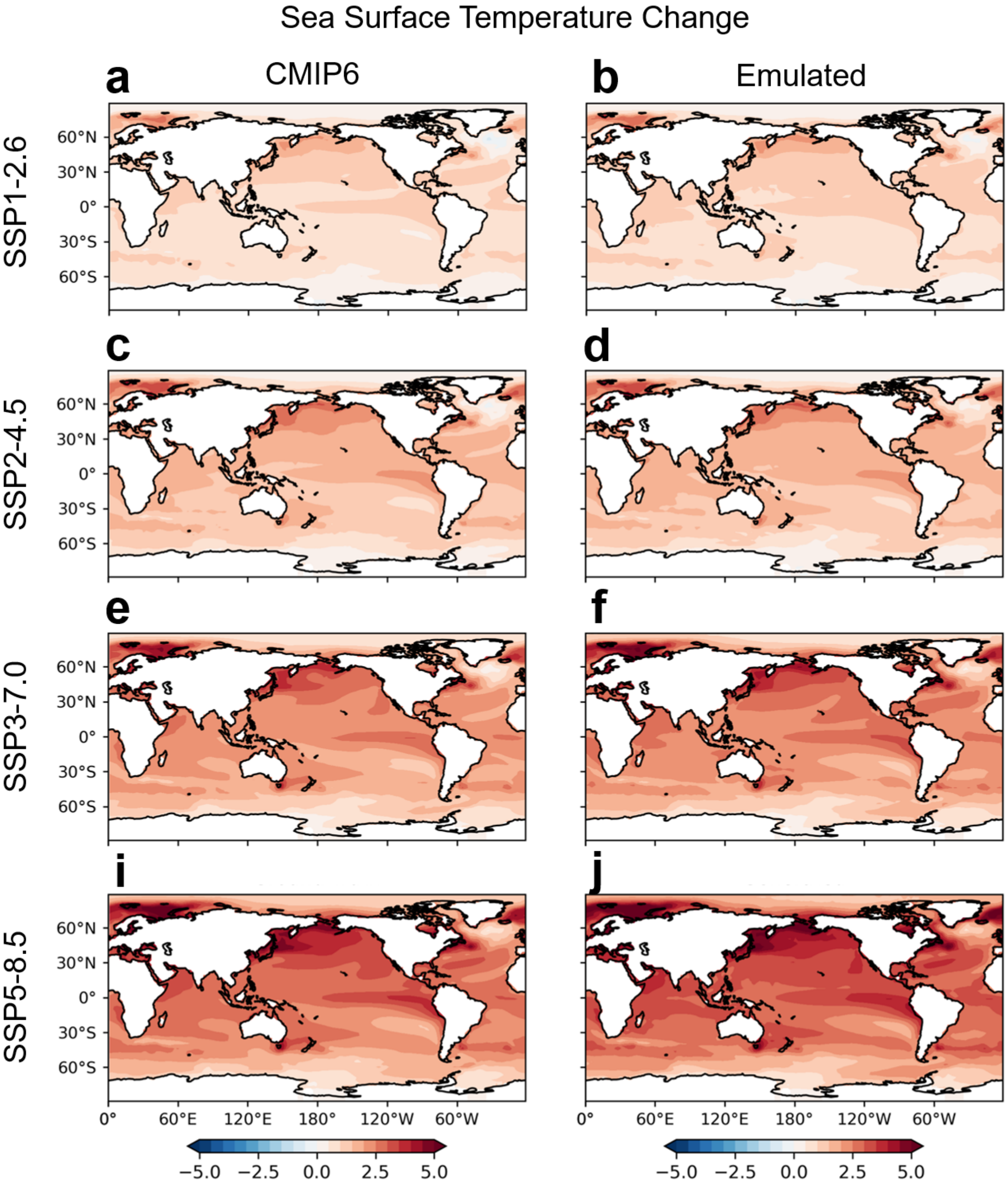

**Extended Data Fig. 9 | Emulation of projected late-21st-century sea surface temperature changes.** Spatial patterns of projected annual mean sea surface temperature anomalies (K) for the late-21st century (2070–2099) relative to the historical baseline (1980–2014). The left and right columns display the CMIP6 multi-model mean and the AI-emulated results, respectively. Rows correspond to four Shared Socioeconomic Pathways: SSP1-2.6 (**a, b**), SSP2-4.5 (**c, d**), SSP3-7.0 (**e, f**), and SSP5-8.5 (**g, h**). The emulator faithfully reproduces key regional features across all forcing scenarios, including the amplified North Pacific warming, the El Niño-like warming pattern in the tropical Pacific, and the asymmetric hemispheric response characterized by enhanced Northern Hemisphere warming and relative cooling over the Southern Ocean.

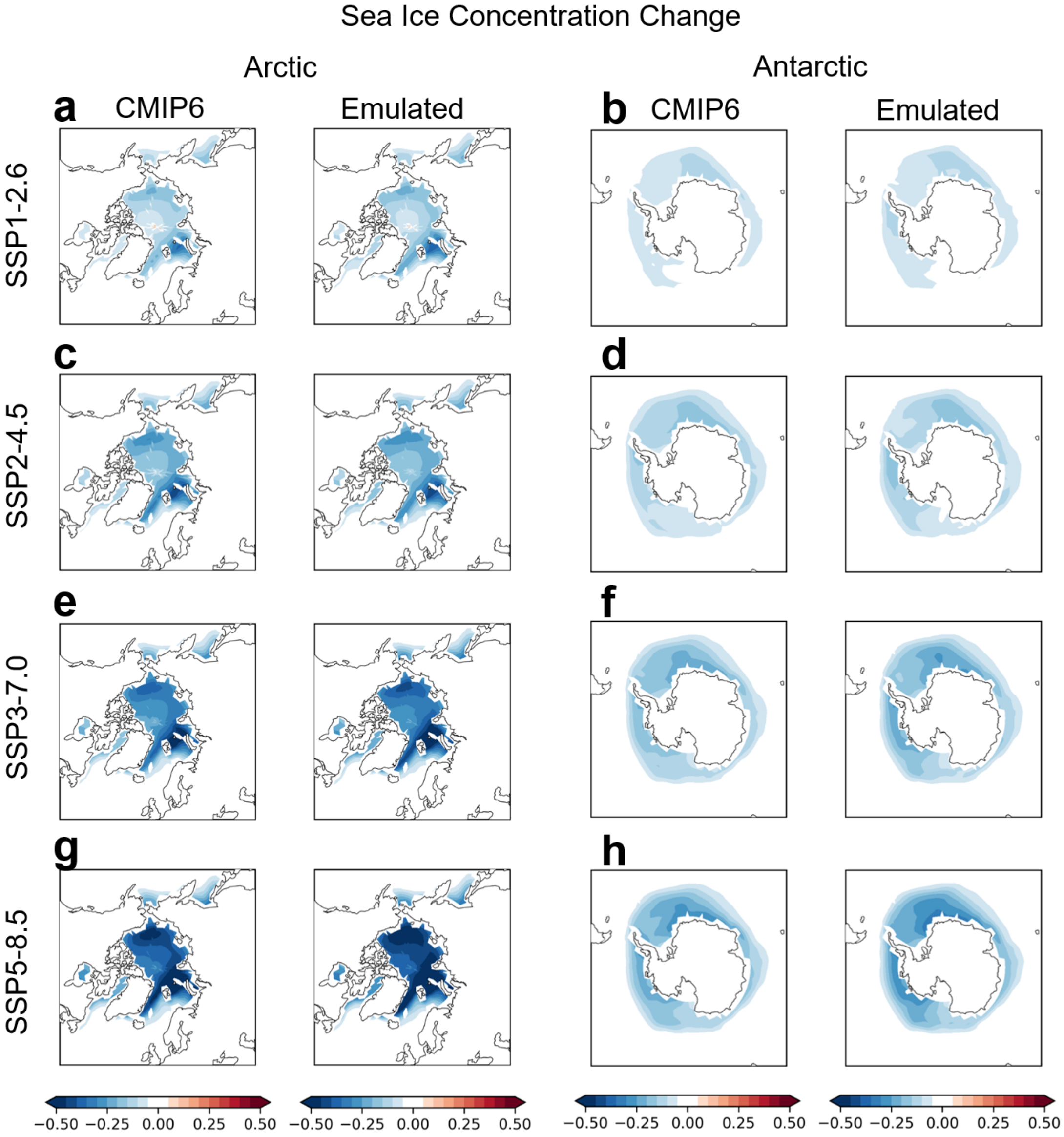

**Extended Data Fig. 10 | Emulation of projected late-21st-century sea-ice concentration changes.** Spatial patterns of projected annual mean sea-ice concentration anomalies (fraction) for the late-21st century (2070–2099) relative to the historical baseline (1980–2014). The figure presents changes in the Arctic (**a, c, e, g**) and Antarctic (**b, d, f, h**) across four Shared Socioeconomic Pathways: SSP1-2.6 (**a, b**), SSP2-4.5 (**c, d**), SSP3-7.0 (**e, f**), and SSP5-8.5 (**g, h**). Within each lettered panel, the left and right maps display the CMIP6 multi-model mean and the AI-emulated result, respectively. Blue shading indicates a decrease in sea-ice concentration (ice loss). The emulator accurately captures the magnitude and spatial extent of sea-ice retreat in both polar regions, with ice loss scaling appropriately with the forcing scenario.